\documentclass[
 reprint,
 superscriptaddress,
 amsmath,amssymb,
pra,
]{revtex4-2}

\usepackage{physics}
\usepackage[utf8]{inputenc}
\usepackage{hyperref}
\usepackage{graphicx}
\usepackage{xspace}
\usepackage{xcolor}
\definecolor{linkred}{RGB}{220,40,30}
\definecolor{citeblue}{RGB}{50,150,215}
\definecolor{urlpink}{RGB}{200,45,120}
\hypersetup{colorlinks=true, linkcolor=linkred, citecolor=citeblue, urlcolor=urlpink}

\usepackage{amsmath}
\makeatletter
\newcounter{algorithm}
\renewcommand\thealgorithm{\arabic{algorithm}}
\def\ext@algorithm{loa}
\def\fname@algorithm{Algorithm}
\def\fps@algorithm{tbp}
\def\ftype@algorithm{8}
\def\fnum@algorithm{\fname@algorithm~\thealgorithm}
\expandafter\newbox\csname fbox@\ftype@algorithm\endcsname
\expandafter\setbox\csname fbox@\ftype@algorithm\endcsname\hbox{}
\newenvironment{algorithm}{\@float{algorithm}}{\end@float}
\makeatother
\newcommand{\orcid}[1]{\,\href{https://orcid.org/#1}{\raisebox{-0.2ex}{\includegraphics[height=1.7ex]{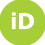}}}}

\begin{document}

\title{As low as possible, but no lower: reliable ground-state energies from noisy quantum Krylov subspace diagonalization}
\author{Tushar Kumar Jain\orcid{0009-0003-6843-2870}}
\affiliation{Department of Chemistry, Indiana University, Bloomington, IN 47405, USA}
\author{Nicholas J. Mayhall\orcid{0000-0002-1312-9781}}
\email{nmayhall@iu.edu}
\affiliation{Department of Chemistry, Indiana University, Bloomington, IN 47405, USA}

\begin{abstract}
Quantum Krylov subspace diagonalization (QKSD) is a promising approach to ground-state energy estimation on early fault-tolerant quantum computers: it avoids the variational optimization loop and uses shallower circuits than quantum phase estimation. However, its main challenge is numerical ill-conditioning on the classical side, which amplifies measurement noise and can produce energies far below the ground state. Thresholding removes these false energies by projecting out noise-sensitive near-linear dependencies. While this works in principle, in practice the energy depends strongly on the chosen cutoff. Existing methods set the cutoff from the overlap matrix or from changes in the energy, but none tests the energy against its noise. We present Statistically Tested Adaptive Increase in Rank (STAIR), which tests the energy of each overlap eigenvector, and each drop in the energy as the rank grows, against their own noise, estimated from the same measurements. Compared with the best existing method on over 4{,}800 molecules, STAIR improves the rate of chemical accuracy from $73\%$ to $88\%$ and reduces the rate of catastrophic errors (above 160~mHa) 165-fold. It reduces the occurrence of false low energies to only $1\%$ of calculations, compared with $25\%$ to $64\%$ for the existing methods. On published data from a 57-qubit IBM quantum processor, the existing methods give errors larger than the spectral width $2.9$ to $550$ times as often as STAIR, and false low energies in $24\%$ to $79\%$ of cases, against $9\%$ for STAIR. Across molecules, spin and lattice models, and hardware data, STAIR is the only method that keeps large errors rare, with the same settings throughout. STAIR thus largely removes a central obstacle to QKSD, bringing it a step closer to quantum advantage in ground-state energy estimation.

\end{abstract}

\maketitle

\section{Introduction}
\label{sec:intro}

Computing the ground- and excited-state energies of molecules and materials is a central problem in quantum chemistry and condensed-matter physics. The dimension of the many-body Hilbert space grows exponentially with system size, so exact diagonalization on a classical computer is limited to small systems, whereas a quantum computer with $n$ qubits holds a state in a space of dimension $2^n$ directly. This makes computing these energies one of the most promising applications of quantum computers and a natural target for quantum advantage~\cite{Cao2019,McArdle2020,Bauer2020}. Which quantum algorithm to use depends on the hardware. Quantum phase estimation (QPE) gives eigenvalues to high precision, but it needs coherent evolution to times of order the inverse of the target precision, and for chemically relevant molecules the resulting circuits are deeper than early fault-tolerant devices are likely to support~\cite{Kitaev1995,Abrams1999,AspuruGuzik2005,Reiher2017,Lee2021,Katabarwa2024}. It also returns the ground-state energy only with a probability equal to the squared overlap of the initial state with the ground state, so it needs a trial state with a large overlap~\cite{Lin2022,Fomichev2024,Lee2023,Halder2023}. The variational quantum eigensolver (VQE) uses shallow circuits, but its classical optimization loop needs sampled energies at every step~\cite{Peruzzo2014,McClean2016,Kandala2017,Grimsley2019,Tilly2022,Gonthier2022} and can meet barren plateaus~\cite{McClean2018,Larocca2025}. Quantum Krylov subspace diagonalization (QKSD) lies between the two. It needs shallower circuits than QPE and no optimization loop: it builds a small basis from real-time evolutions of one reference state and obtains the energies from a single classical generalized eigenvalue problem (GEVP)~\cite{Parrish2019,Stair2020,Klymko2022,Cortes2022,Motta2024}. It has been run on superconducting hardware for lattice models with up to 56 sites~\cite{Yoshioka2025}.

The Krylov basis consists of $M$ time-evolved copies of the reference, $\{\ket{\phi_0},e^{-i\hat H\tau}\ket{\phi_0},\dots,e^{-i(M-1)\hat H\tau}\ket{\phi_0}\}$, and the GEVP is formed from the projected Hamiltonian $\mathbf H$ and the overlap matrix $\mathbf S$ of this basis. The time step $\tau$ is kept small to limit the Trotter error and to avoid aliasing of the Krylov basis (Sec.~\ref{sec:gevp}). Consecutive Krylov vectors then differ only slightly, so they are nearly parallel, and $\mathbf S$ has some eigenvalues close to zero, which give it a large condition number~\cite{Stair2020,Klymko2022,Shen2023,Jain2026}. Both matrices are estimated from a finite number of measurements, so the measured matrices $\widetilde{\mathbf H}$ and $\widetilde{\mathbf S}$ carry noise. Because $\widetilde{\mathbf S}$ is ill-conditioned, solving the GEVP amplifies this noise, and the GEVP can return roots far below the ground-state energy $E_0$~\cite{Epperly2022,Lee2024,Kirby2024}. This instability is a central obstacle for QKSD and for other quantum subspace methods that solve a GEVP built from measured matrices~\cite{Motta2024,Urbanek2020}.

The standard remedy is thresholding, also called canonical orthogonalization~\cite{Lowdin1970}. We call the eigenvectors of $\widetilde{\mathbf S}$ overlap eigenvectors, or simply directions, and their eigenvalues overlap eigenvalues. Thresholding discards the directions whose overlap eigenvalues fall below a cutoff and solves the GEVP in the span of the rest. We call the number of directions kept the retained rank. Because thresholding always keeps the directions with the largest overlap eigenvalues, choosing the cutoff and choosing the retained rank are the same decision.

Epperly, Lin, and Nakatsukasa proved that thresholding gives an accurate ground-state energy despite the noise, provided the cutoff is chosen correctly~\cite{Epperly2022}. The correct cutoff, however, depends on constants that are not known in practice and on the noise level, which is not known exactly and must be estimated from the number of measurements or from the data. In practice the cutoff is therefore chosen by a user-defined rule which affects the result. A cutoff that is too small keeps directions dominated by noise and gives false low roots (eigenvalue estimates that violate the variational principle), and one that is too large removes directions needed to represent the ground state and gives an energy above the exact eigenvalue~\cite{LeeChoi2025,Mirzakhani2026,Oliveira2026}. Kirby's error bounds show this trade-off~\cite{Kirby2024}. Several methods have been proposed that choose the cutoff from the number of measurements or from the data: the overlap-bound cutoff~\cite{Lee2024}, the joint-bound cutoff~\cite{Kanasugi2025,Kirby2024}, the trace criterion~\cite{Getelina2024}, AutoThresholding~\cite{Epperly2022} and the jump criterion of Urbanek and co-workers~\cite{Urbanek2020}. Each of these methods is described in Sec.~\ref{sec:published}. Hardware demonstrations have used a fixed cutoff, a constant chosen in advance~\cite{Klymko2022}, which cannot follow noise that decreases with the number of measurements.

\begin{figure*}[!t]
\centering
\includegraphics[width=\textwidth]{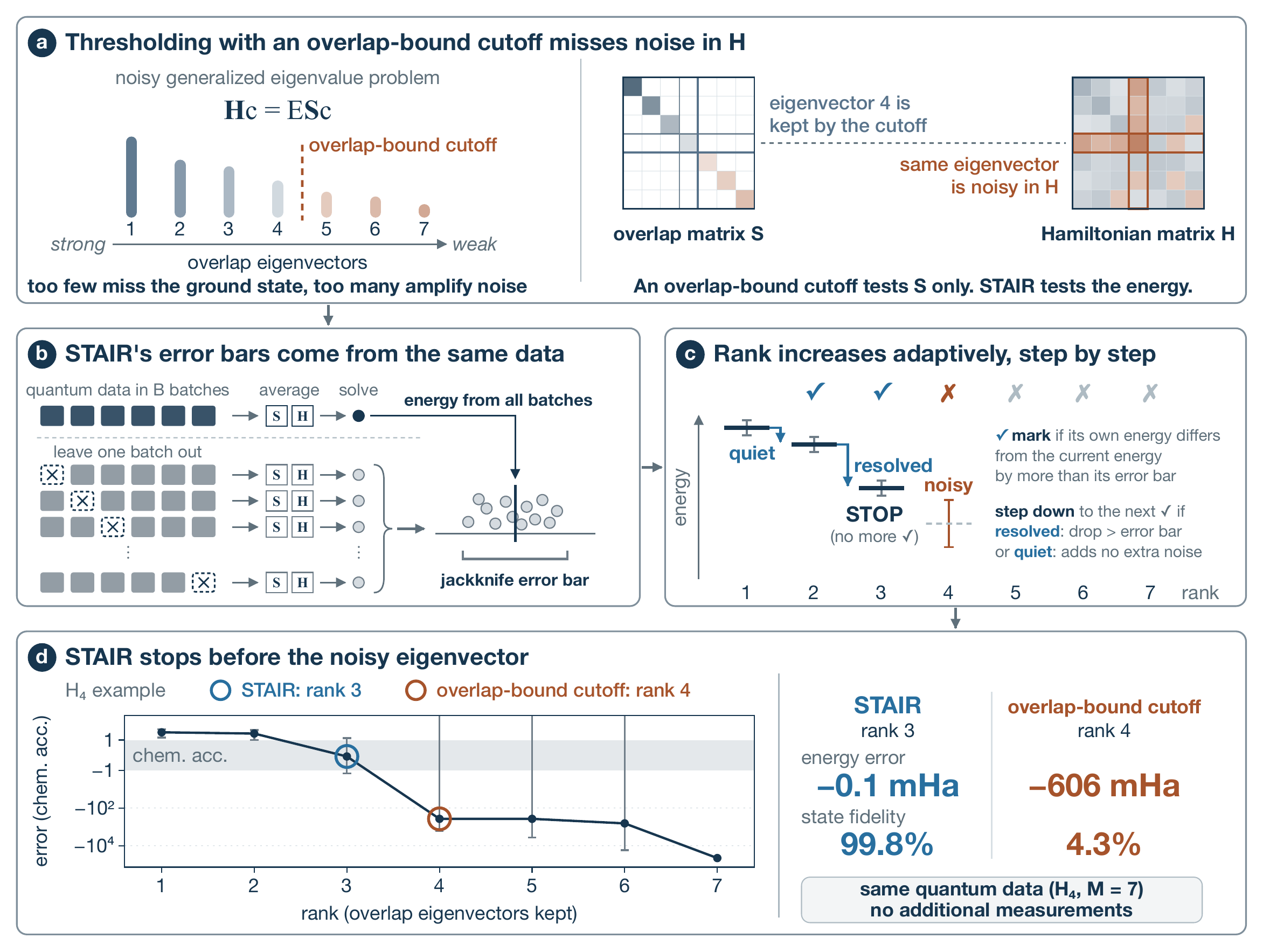}
\caption{Schematic of STAIR, shown on a noisy QKSD calculation for H$_4$ with its bonds stretched by a factor of $1.18$ (6-31G basis set and $M=7$). (a) The overlap-bound cutoff keeps eigenvector 4, whose Hamiltonian elements are noisy; $\widetilde{\mathbf S}$ and $\widetilde{\mathbf H}$ are drawn in the overlap eigenbasis. (b) The jackknife error bars: every quantity is recomputed with each of the $B$ measurement batches left out in turn. (c) STAIR marks ($\checkmark$) the eigenvectors whose own energy differs from the current energy by more than its error bar, and steps down to the next mark if the drop is larger than its error bar or the step adds no more noise than the energy already carries. Heights and error bars in (a)--(c) are not to scale. (d) Energy error at each rank, in units of chemical accuracy, with jackknife error bars, and the energy error and state fidelity at the ranks returned by the two methods. STAIR stops at rank 3, and the one extra eigenvector kept by the overlap-bound cutoff gives an energy 606~mHa below $E_0$.}
\label{fig:mechanism}
\end{figure*}

In QKSD, however, a direction can lie well above the overlap noise and still have an unreliable energy, because the Hamiltonian matrix is measured separately. The overlaps come from Hadamard tests~\cite{Cleve1998,Aharonov2009} between Krylov vectors, whereas the Hamiltonian elements are measured by sampling the Pauli terms of $\hat H$ one at a time or in commuting groups~\cite{Verteletskyi2020}, by sampling factorized forms of $\hat H$~\cite{Huggins2021,Cohn2021,YenIzmaylov2021}, by other schemes that reduce the number of measurements~\cite{Zhang2024,LeeChoi2025,Patel2025}, or by finite differences of the time evolution~\cite{Seki2021,Kanasugi2025}. In each case, $\widetilde{\mathbf S}$ and $\widetilde{\mathbf H}$ carry independent noise of different size. Consider a direction whose overlap eigenvalue is small but still above the overlap noise, so that a cutoff set by the overlap noise keeps it. Its Hamiltonian noise, however, is divided by the same small eigenvalue, and can give a false low root or an inaccurate ground-state energy (Fig.~\ref{fig:mechanism} and Sec.~\ref{sec:cutoff_misses}). The methods above account for this only in part: the overlap-bound cutoff and the trace criterion use only $\widetilde{\mathbf S}$, the joint-bound cutoff includes the Hamiltonian noise but through one bound for the whole matrix, $\lVert\Delta\mathbf H\rVert/\lVert\hat H\rVert$, and AutoThresholding and the jump criterion of Urbanek and co-workers follow the energy but judge its changes without a noise scale. \textit{We are not aware of a method that tests the energy contributed by each retained direction against its own measured noise}.

The goal of this work is to reduce the effect of noise on the stability of the GEVP in QKSD. We do this within thresholding, by choosing the retained rank from the energy information in each direction, using only data that are already measured. To this end, we propose a new thresholding method called Statistically Tested Adaptive Increase in Rank (STAIR). Like every thresholding method, it keeps the overlap eigenvectors with the largest eigenvalues, but it chooses how many to keep by statistical tests instead of from a preset noise scale. STAIR marks the overlap eigenvectors whose energy differs from the current energy by more than its noise, and then moves up through the marked ranks only when the energy drop is larger than the noise of the drop or when the step adds no more noise than the energy already carries. It estimates the noise of every energy with a jackknife: the measurements are split into batches, the energy is recomputed with one batch left out at a time, and the spread of these energies gives the noise. STAIR therefore needs no noise model and no extra measurements.

We first show what an overlap cutoff, a cutoff set from the overlap eigenvalues alone, does not test and build STAIR from this (Sec.~\ref{sec:theory}). We then compare it with previously proposed thresholding methods on over 4{,}800 benchmark molecules and show it on six common molecules (Sec.~\ref{sec:results}). On the benchmark molecules, STAIR has the highest success rate and the fewest large errors of the thresholding methods compared. It reaches chemical accuracy in $88.1\%$ of 57{,}402 noisy QKSD calculations, against $73.4\%$ for AutoThresholding, the best of the other methods, and gives catastrophic errors (above 160~mHa, one hundred times chemical accuracy) in only $0.04\%$ of the calculations, against $6.9\%$ for AutoThresholding. We also test STAIR on data from the QKSD experiment of Ref.~\citenum{Yoshioka2025} on 57 qubits of an IBM quantum processor (Sec.~\ref{sec:hardware}), which carry gate noise and the errors left by error mitigation in addition to sampling noise. Over 960 bootstrap resamples of these data, STAIR has large errors (an error larger than the width of the whole spectrum) in only $0.11\%$ of the resamples, compared against $0.31\%$ for AutoThresholding and $37\%$ to $60\%$ for the other methods. STAIR also protects against non-variational roots: its energies lie more than three coupling units below $E_0$ in $9\%$ of the resamples, against $24\%$ to $79\%$ for the other methods.

\section{Theory}
\label{sec:theory}

\subsection{Noisy GEVP and measurement model}
\label{sec:gevp}

Starting from a reference state $\ket{\phi_0}$, QKSD builds the Krylov basis
\begin{equation}
\ket{\phi_n}=e^{-in\hat H\tau}\ket{\phi_0},\qquad n=0,1,\dots,M-1,
\label{eq:krylov}
\end{equation}
and solves the GEVP
\begin{equation}
\mathbf H\mathbf c=E\,\mathbf S\mathbf c,\qquad
H_{jn}=\bra{\phi_j}\hat H\ket{\phi_n},\qquad
S_{jn}=\braket{\phi_j}{\phi_n}.
\label{eq:gevp}
\end{equation}
We set $\hbar=1$. With exact time evolution, both matrices are Toeplitz,
\begin{equation}
S_{jn}=c(n-j),\quad H_{jn}=h(n-j),
\label{eq:toeplitz}
\end{equation}
with $c(k)=\bra{\phi_0}e^{-ik\hat H\tau}\ket{\phi_0}$ and $h(k)=\bra{\phi_0}\hat He^{-ik\hat H\tau}\ket{\phi_0}$, so the measured data are the lags $c(1),\dots,c(M-1)$ and $h(0),\dots,h(M-1)$.

The time step $\tau$ involves a trade-off. Resolving energies separated by $\Delta E$ needs a total evolution time $\sim M\tau$ of order $1/\Delta E$~\cite{Klymko2022}. A large $\tau$ reaches this time with few vectors, but the evolution between consecutive vectors is then longer, and in Trotterized circuits a longer step gives more Trotter error unless it is split into more Trotter steps, which makes the circuits deeper~\cite{Childs2021,Mirzakhani2026}. A large $\tau$ also causes aliasing. An eigenstate of energy $E$ enters $\ket{\phi_n}$ with the phase $e^{-inE\tau}$, which does not change when $E$ is shifted by $2\pi/\tau$, so the basis cannot separate energies that differ by a multiple of $2\pi/\tau$~\cite{Shen2023}. This cannot happen when $\tau<2\pi/W$, where $W$ is the width of the spectrum, and error analyses of real-time QKSD take $\tau=\pi/W$~\cite{Kirby2024}. The time step is thus kept small, to limit the Trotter error and to avoid aliasing. A small $\tau$, however, makes consecutive Krylov vectors nearly parallel, as explained in Sec.~\ref{sec:why}.

Each $c(k)$ is measured with Hadamard tests, whereas each $h(k)$ can be measured with any of the schemes in Sec.~\ref{sec:intro}. The measured matrices are $\widetilde{\mathbf S}=\mathbf S+\Delta\mathbf S$ and $\widetilde{\mathbf H}=\mathbf H+\Delta\mathbf H$. Because $c(0)=1$ is known, $\Delta\mathbf S$ consists of the errors in $2(M-1)$ measured numbers, the real and imaginary parts of $c(1),\dots,c(M-1)$. Because $h(0)$ is real, $\Delta\mathbf H$ consists of the errors in $2M-1$ numbers, the real part of $h(0)$ and the real and imaginary parts of $h(1),\dots,h(M-1)$. The two sets come from separate measurements, so $\Delta\mathbf S$ and $\Delta\mathbf H$ are independent.

\subsection{Why thresholding is needed}
\label{sec:why}

The Krylov vectors are equally spaced in time, so any two consecutive vectors have the overlap $c(1)=\bra{\phi_0}e^{-i\hat H\tau}\ket{\phi_0}$. Expanding $e^{-i\hat H\tau}$ to second order in $\tau$ gives
\begin{equation}
|c(1)|^2=1-\sigma_E^2\tau^2+O(\tau^4),
\label{eq:c1}
\end{equation}
where $\sigma_E^2=\bra{\phi_0}\hat H^2\ket{\phi_0}-\bra{\phi_0}\hat H\ket{\phi_0}^2$ is the energy variance of the reference.

If $\sigma_E=0$, the reference is an eigenstate, $|c(1)|=1$, and every Krylov vector is the reference times a phase. $\mathbf S$ then has rank one and is singular for $M\ge2$. More generally, $\mathbf S$ is singular whenever the Krylov vectors are linearly dependent, for example when $M$ exceeds the number of eigenstates in the reference. Analytically, a singular $\mathbf S$ does no harm: if $\sum_nc_n\ket{\phi_n}=0$, then also $\mathbf H\mathbf c=0$, so the null vectors of $\mathbf S$ are null vectors of $\mathbf H$ too, and removing them gives the exact energies of the Krylov subspace.

If $\sigma_E\tau$ is small but nonzero, Eq.~\eqref{eq:c1} shows that consecutive vectors are nearly parallel. $\mathbf S$ is then ill-conditioned rather than singular: its smallest eigenvalues are many orders of magnitude below its largest. In finite-precision arithmetic, eigenvalues below about $u\lVert\mathbf S\rVert$, where $u\approx10^{-16}$ is the relative rounding error of double precision, cannot be distinguished from zero, so these directions have to be removed even without measurement noise~\cite{Epperly2022}.

The main problem is the noise from finite sampling, which is many orders of magnitude larger than these rounding errors. Let $\lambda_q$ and $\tilde\lambda_q$ be the eigenvalues of $\mathbf S$ and $\widetilde{\mathbf S}$, both in decreasing order, and let $\mathbf u_q$ be the eigenvectors of $\widetilde{\mathbf S}$, the directions. Weyl's inequality~\cite{HornJohnson2012} gives
\begin{equation}
|\tilde\lambda_q-\lambda_q|\le\lVert\Delta\mathbf S\rVert_2,
\label{eq:weyl}
\end{equation}
where $\lVert\Delta\mathbf S\rVert_2$ is the largest absolute eigenvalue of $\Delta\mathbf S$. A direction with $\lambda_q\lesssim\lVert\Delta\mathbf S\rVert_2$ can therefore have a measured $\tilde\lambda_q$ much smaller than $\lambda_q$, or even negative. Solving the GEVP divides the noise in $\widetilde{\mathbf H}$ along $\mathbf u_q$ by $\tilde\lambda_q$ (Sec.~\ref{sec:cutoff_misses}), so a direction with a tiny $\tilde\lambda_q$ can give a root far below $E_0$, and a negative $\tilde\lambda_q$ makes $\widetilde{\mathbf S}$ indefinite, so the GEVP can have complex roots. The noisy GEVP can thus be unstable even when $\mathbf S$ is not singular.

Thresholding stabilizes the GEVP by discarding the eigenvectors of $\widetilde{\mathbf S}$ whose eigenvalues fall below a cutoff $\epsilon$ and solving the GEVP in the span of the remaining $r_\epsilon=\#\{q:\tilde\lambda_q>\epsilon\}$ eigenvectors. With $\mathbf U_r=[\mathbf u_1,\dots,\mathbf u_r]$, projecting both matrices onto the kept eigenvectors gives $\mathbf U_r^\dagger\widetilde{\mathbf S}\mathbf U_r=\boldsymbol\Lambda_r=\mathrm{diag}(\tilde\lambda_1,\dots,\tilde\lambda_r)$ and $\mathbf U_r^\dagger\widetilde{\mathbf H}\mathbf U_r$, and the GEVP in their span is
\begin{equation}
\mathbf U_r^\dagger\widetilde{\mathbf H}\mathbf U_r\,\mathbf z=E\,\boldsymbol\Lambda_r\mathbf z.
\label{eq:proj_gevp}
\end{equation}
Because $\boldsymbol\Lambda_r$ is diagonal with positive entries, the substitution $\mathbf z=\boldsymbol\Lambda_r^{-1/2}\mathbf y$ turns Eq.~\eqref{eq:proj_gevp} into a standard eigenvalue problem, whose lowest eigenvalue is the energy at rank $r$,
\begin{equation}
\widetilde E_r=\lambda_{\min}\!\left(\boldsymbol\Lambda_r^{-1/2}\mathbf U_r^\dagger\widetilde{\mathbf H}\mathbf U_r\boldsymbol\Lambda_r^{-1/2}\right).
\label{eq:Er}
\end{equation}
With $\mathbf y_r$ the eigenvector that belongs to $\widetilde E_r$, the returned state has the Krylov coefficients $\mathbf c_r=\mathbf U_r\boldsymbol\Lambda_r^{-1/2}\mathbf y_r$. Every kept eigenvalue exceeds $\epsilon$, so the noise in $\widetilde{\mathbf H}$ is amplified by at most $1/\epsilon$. Every cutoff between $\tilde\lambda_{r+1}$ and $\tilde\lambda_r$ gives the same rank, so choosing the cutoff and choosing the retained rank are the same decision. Next we look at how this choice affects the accuracy of the energy.

\subsection{Why the energy must be tested against its noise}
\label{sec:cutoff_misses}

To decide how many directions to keep, we first need to know how the noise in $\widetilde{\mathbf H}$ and $\widetilde{\mathbf S}$ enters the energy. A state in the Krylov space, $\ket{\psi}=\sum_nc_n\ket{\phi_n}$, has $\bra{\psi}\hat H\ket{\psi}=\mathbf c^\dagger\mathbf H\mathbf c$ and $\braket{\psi}{\psi}=\mathbf c^\dagger\mathbf S\mathbf c$, so its energy is the Rayleigh quotient
\begin{equation}
E(\mathbf c)=\frac{\mathbf c^\dagger\mathbf H\mathbf c}{\mathbf c^\dagger\mathbf S\mathbf c}.
\label{eq:Ec}
\end{equation}
In the Rayleigh--Ritz method, the ground-state energy is approximated by the minimum of $E(\mathbf c)$ over all $\mathbf c$. At the minimum, the derivative of $E(\mathbf c)$ with respect to $\mathbf c^\dagger$ is zero, which gives $\mathbf H\mathbf c=E(\mathbf c)\,\mathbf S\mathbf c$, the GEVP of Eq.~\eqref{eq:gevp}, so the lowest root of the GEVP is the minimum of $E(\mathbf c)$ over the Krylov space.

The simplest rule keeps every direction whose overlap eigenvalue lies above the overlap noise. To see what such a cutoff controls, consider the state defined by a single direction. Each direction $\mathbf u_q$ is a vector of Krylov coefficients, so its exact energy is $E_q=E(\mathbf u_q)$, and the energy computed from the measured matrices is $\widetilde E_q=\mathbf u_q^\dagger\widetilde{\mathbf H}\mathbf u_q/\tilde\lambda_q$, because $\mathbf u_q^\dagger\widetilde{\mathbf S}\mathbf u_q=\tilde\lambda_q$. Writing $\widetilde{\mathbf H}=\mathbf H+\Delta\mathbf H$ and $\widetilde{\mathbf S}=\mathbf S+\Delta\mathbf S$ in $\widetilde E_q$ and subtracting $E_q$ gives, without approximation,
\begin{align}
\delta E_q=\widetilde E_q-E_q
&=\frac{\mathbf u_q^\dagger\mathbf H\mathbf u_q+\mathbf u_q^\dagger\Delta\mathbf H\mathbf u_q}{\mathbf u_q^\dagger\mathbf S\mathbf u_q+\mathbf u_q^\dagger\Delta\mathbf S\mathbf u_q}-\frac{\mathbf u_q^\dagger\mathbf H\mathbf u_q}{\mathbf u_q^\dagger\mathbf S\mathbf u_q}\nonumber\\
&=\frac{\mathbf u_q^\dagger\left(\Delta\mathbf H-E_q\Delta\mathbf S\right)\mathbf u_q}{\tilde\lambda_q},
\label{eq:onedir}
\end{align}
where the last step uses $\mathbf u_q^\dagger\mathbf S\mathbf u_q+\mathbf u_q^\dagger\Delta\mathbf S\mathbf u_q=\tilde\lambda_q$. An overlap cutoff controls the denominator but not the numerator, which contains the Hamiltonian noise along $\mathbf u_q$. 
For example, two directions with $\tilde\lambda_q=10^{-3}$ both pass a cutoff of $10^{-4}$. A numerator error of $10^{-6}$~Ha in the first gives $\delta E_q=10^{-3}$~Ha, but a numerator error of $10^{-3}$~Ha in the second gives $\delta E_q=1$~Ha. The cutoff cannot tell these directions apart, so a direction above the overlap noise can still have an energy dominated by Hamiltonian noise.

Raising the cutoff does not solve this, because a direction with a noisy energy can have a larger $\tilde\lambda_q$ than a useful one. Every cutoff then makes one of two errors. A cutoff below the noisy direction keeps it (over-retention), and the reported energy can lie below $E_0$ while the returned state is poor, as direction 4 in Fig.~\ref{fig:mechanism} shows. A cutoff above it also removes the useful direction (under-retention), and the energy is too high. Bounding the condition number $\tilde\lambda_1/\tilde\lambda_r$ instead does not help, because it is also built from the overlap eigenvalues alone: keeping it below a bound $K$ is the same as the cutoff $\epsilon=\tilde\lambda_1/K$, so it makes the same two errors.

Because the problem lies in the energy, the next idea is to add the directions one at a time and watch how the energy changes, as AutoThresholding and the jump criterion of Urbanek and co-workers do (Sec.~\ref{sec:published}). We now show that this is not enough either: noise can lower the energy as much as a useful direction does, so an energy drop means something only when it is compared with its noise. To see what one more direction does, let $\mathbf c_{q-1}$ be the Krylov coefficients of the ground-state estimate at rank $q-1$ (Sec.~\ref{sec:why}), normalized so that $\mathbf c_{q-1}^\dagger\widetilde{\mathbf S}\mathbf c_{q-1}=1$ and therefore $\mathbf c_{q-1}^\dagger\widetilde{\mathbf H}\mathbf c_{q-1}=\widetilde E_{q-1}$, and add the direction $\mathbf u_q$ to it. Because $\mathbf c_{q-1}$ is a combination of $\mathbf u_1,\dots,\mathbf u_{q-1}$, $\mathbf u_q^\dagger\widetilde{\mathbf S}\mathbf c_{q-1}=0$, and in the basis $\{\mathbf c_{q-1},\mathbf u_q\}$ the projected matrices are
\begin{equation}
\widetilde{\mathbf H}_2=\begin{pmatrix}\widetilde E_{q-1}&\tilde b_q^*\\ \tilde b_q&\mathbf u_q^\dagger\widetilde{\mathbf H}\mathbf u_q\end{pmatrix},\qquad
\widetilde{\mathbf S}_2=\begin{pmatrix}1&0\\0&\tilde\lambda_q\end{pmatrix},
\label{eq:twobytwo}
\end{equation}
where the coupling $\tilde b_q=\mathbf u_q^\dagger\widetilde{\mathbf H}\mathbf c_{q-1}$ is the Hamiltonian matrix element between the current state and the new direction. To measure energy differences from the current energy, we subtract $\widetilde E_{q-1}\widetilde{\mathbf S}_2\mathbf z$ from both sides of $\widetilde{\mathbf H}_2\mathbf z=E\,\widetilde{\mathbf S}_2\mathbf z$ and write $\Delta E=E-\widetilde E_{q-1}$, which gives
\begin{equation}
\begin{pmatrix}0&\tilde b_q^*\\ \tilde b_q&\tilde d_q\end{pmatrix}\mathbf z=\Delta E\begin{pmatrix}1&0\\0&\tilde\lambda_q\end{pmatrix}\mathbf z,
\label{eq:shifted2}
\end{equation}
with
\begin{equation}
\tilde d_q=\mathbf u_q^\dagger\widetilde{\mathbf H}\mathbf u_q-\widetilde E_{q-1}\tilde\lambda_q=\tilde\lambda_q\left(\frac{\mathbf u_q^\dagger\widetilde{\mathbf H}\mathbf u_q}{\tilde\lambda_q}-\widetilde E_{q-1}\right).
\label{eq:dq}
\end{equation}
The ratio in parentheses is the energy of the new direction alone, so $\tilde d_q$ compares that energy with the current energy, weighted by $\tilde\lambda_q$. We call $\tilde d_q$ the energy contrast of direction $q$. Setting the determinant of Eq.~\eqref{eq:shifted2} to zero gives $\tilde\lambda_q\Delta E^2-\tilde d_q\Delta E-|\tilde b_q|^2=0$, whose lower root is
\begin{equation}
\Delta E=\frac{\tilde d_q-\sqrt{\tilde d_q^{\,2}+4\tilde\lambda_q|\tilde b_q|^2}}{2\tilde\lambda_q}\le0.
\label{eq:twolevel}
\end{equation}

Equation~\eqref{eq:twolevel} shows that a new direction can lower the energy in two ways. If it is not coupled to the current state, $\tilde b_q=0$, the two roots are $\Delta E=0$, the current state, and $\Delta E=\tilde d_q/\tilde\lambda_q$, the new direction alone, so the energy drops only if the new direction lies below the current energy, $\tilde d_q<0$. If it is coupled, $\tilde b_q\neq0$, the current state and the new direction mix, and the energy drops even when $\tilde d_q>0$. For $\tilde d_q>0$ and a weak coupling, $\tilde\lambda_q|\tilde b_q|^2\ll\tilde d_q^{\,2}$, the drop is about $|\tilde b_q|^2/\tilde d_q$, as in second-order perturbation theory.

Noise can produce a drop in either way. Hamiltonian noise along $\mathbf u_q$ can make $\tilde d_q$ negative, and the drop $|\tilde d_q|/\tilde\lambda_q$ is then large when $\tilde\lambda_q$ is small, as in Eq.~\eqref{eq:onedir}. Noise in the coupling can make $|\tilde b_q|$ larger than its exact value and give a drop of about $|\tilde b_q|^2/\tilde d_q$. Because $\Delta E\le0$ in Eq.~\eqref{eq:twolevel} whatever the noise, adding a direction never raises the energy. Noise therefore never appears as a rise that a rule could reject, only as a drop that looks like a real one.

To see this more explicitly, consider the following constructed example.
Suppose that directions 2 and 3 both lie above the overlap noise, with $\tilde\lambda_2>\tilde\lambda_3$, and write $d_q$ and $b_q$ for the values of $\tilde d_q$ and $\tilde b_q$ without noise. Direction 2 lies slightly above the current energy, with $d_2>0$ but smaller than the noise in $\tilde d_2$, and it is almost uncoupled from the current state, with $b_2\approx0$, much smaller than the noise in $\tilde b_2$. By Eq.~\eqref{eq:twolevel}, adding it lowers the energy by about $|b_2|^2/d_2\approx0$. Direction 3 lies clearly above the current energy, with $d_3>0$ and larger than the noise in $\tilde d_3$, and it is coupled to the current state, with $|b_3|$ larger than the noise in $\tilde b_3$. Adding it lowers the energy by about $|b_3|^2/d_3$. Without noise, therefore, only direction 3 lowers the energy.

With noise, direction 2 can also lower the energy, in either of the two ways above. First, through its own energy: because $d_2$ is smaller than its noise, the noise can make $\tilde d_2<0$, and the energy then drops by about $|\tilde d_2|/\tilde\lambda_2$. Second, through its coupling: because $b_2\approx0$ is much smaller than its noise, $|\tilde b_2|$ is set by the noise rather than by $b_2$, and the energy drops by about $|\tilde b_2|^2/\tilde d_2$. Either drop comes only from noise, and it can be as large as the real drop from direction 3. For direction 3, $d_3$ and $|b_3|$ are larger than their noise, so its drop stays close to $|b_3|^2/d_3$. Both directions then lower the measured energy, one because of noise and one for a real reason. A rule that judges a drop only by its size, as AutoThresholding does, cannot tell which is which. A cutoff cannot either: because $\tilde\lambda_2>\tilde\lambda_3$, every cutoff that keeps direction 3 also keeps direction 2.

What separates the two directions is the size of each quantity compared with its noise. A rule for the retained rank therefore has to compare both ways in which a direction lowers the energy with their noise: the energy of the direction alone, $\tilde d_q$, and the drop that its coupling $\tilde b_q$ produces. STAIR is built on this comparison, with the noise estimated from the measured data by a jackknife over measurement batches (Secs.~\ref{sec:marks} and~\ref{sec:climb}). In the example, STAIR does not count direction 2 as a gain, because its energy and its coupling lie within their noise, and it keeps rank 3 only if the drop from rank 1 to rank 3 is larger than the noise that directions 2 and 3 bring in together.

\subsection{Existing thresholding methods}
\label{sec:published}

The methods listed in Sec.~\ref{sec:intro} choose the cutoff or the retained rank from the number of measurements or from the measured data. They take the two approaches examined in Sec.~\ref{sec:cutoff_misses}: the overlap-bound cutoff, the joint-bound cutoff and the trace criterion set a cutoff from the overlap eigenvalues, and AutoThresholding and the jump criterion follow the energy. The overlap-bound cutoff estimates the size of the overlap noise from the number of overlap measurements~\cite{Lee2024},
\begin{equation}\epsilon_{\rm OB}=\frac{2M\sqrt{2\ln2M}}{\sqrt{M_S}},
\label{eq:eps_ob}
\end{equation}
where $M_S=2(M-1)N$ is the total number of overlap measurements, with $N$ Hadamard-test shots, each with outcome $\pm1$, for each real and imaginary part of each overlap lag $c(k)$, and keeps the directions with $\tilde\lambda_q>\epsilon_{\rm OB}$. It uses only the overlap noise. The joint-bound cutoff~\cite{Kirby2024,Kanasugi2025} is
\begin{equation}
\epsilon_{\rm JB}=\min\left\{1,\max\left(b_S,\,b_H/\lVert\hat H\rVert\right)\right\},
\label{eq:eps_jb}
\end{equation}
where $b_S$ and $b_H$ are bounds on $\lVert\Delta\mathbf S\rVert$ and $\lVert\Delta\mathbf H\rVert$. It includes the Hamiltonian noise, but as one bound for the whole matrix relative to the norm of $\hat H$, and it applies the same cutoff to every direction. The trace criterion keeps the rank whose largest eigenvalues add up closest to the trace, $\min_r\big|\sum_{q\le r}\tilde\lambda_q-\mathrm{tr}\,\widetilde{\mathbf S}\big|$~\cite{Getelina2024}, and uses $\widetilde{\mathbf S}$ alone, without a noise scale.

AutoThresholding watches the energy~\cite{Epperly2022}. It starts from a cutoff $\epsilon_0$, adds one direction at a time, and returns the rank before the first step whose relative energy change, $|\widetilde E_{r+1}-\widetilde E_r|/\min(|\widetilde E_r|,|\widetilde E_{r+1}|)$, exceeds a tolerance $\rho$. It compares each drop with a fixed fraction of the energy, not with the noise of that drop. The jump criterion of Urbanek and co-workers~\cite{Urbanek2020} watches the energy in the same way. It adds directions as long as the lowest energy decreases smoothly and stops before the first abrupt change, which they take as the sign of a spurious root. AutoThresholding sets the size of such an abrupt change with its tolerance $\rho$, so we do not run the jump criterion separately.

None of these rules tests what each direction adds to the energy against its own noise. A related test is used by De Vriendt and co-workers, who stop adding Krylov vectors when the change in the ground-state energy falls below a multiple of its batch standard deviation~\cite{DeVriendt2026}. It tests the energy against measured noise, but it decides how many Krylov vectors to build, not how many overlap eigenvectors to keep for a given basis. In the unitary version of QKSD, which projects $e^{-i\hat H\tau}$ instead of $\hat H$ and which we call UQKSD, both matrices come from the same overlaps~\cite{Klymko2022,Cortes2022}, so there is no separate Hamiltonian noise for an overlap cutoff to miss (Appendix~\ref{app:uqksd}).

In Sec.~\ref{sec:results} we compare STAIR with these four rules. Oliveira, Ziems, and Glaser compared a fixed cutoff, the elbow of the singular values, a variant of Kirby's rule and the scaling of the overlap-bound cutoff, and found the last the most accurate and the elbow the least~\cite{Oliveira2026}, so we use the overlap-bound cutoff as the main reference. Appendix~\ref{app:comparators} gives the settings we use.

\subsection{STAIR: marking the directions}
\label{sec:marks}

\begin{algorithm}[!t]
\begin{minipage}{\columnwidth}
\small\leftskip=0pt\rightskip=0pt\parfillskip=0pt plus 1fil\relax 
\hrule\vspace{3pt}
\refstepcounter{algorithm}\label{alg:stair}%
\noindent\textbf{Algorithm~\thealgorithm.} STAIR for one noisy QKSD calculation.\vspace{2pt}
\hrule\vspace{4pt}
\textbf{Input:} the lags $c(k)$ and $h(k)$ in $B$ independent batches.
\begin{enumerate}\setlength{\itemsep}{1pt}
\item \textbf{Matrices and leave-one-out samples.} Average the batches to form the measured matrices $\widetilde{\mathbf S}$ and $\widetilde{\mathbf H}$. For each batch $b$, form the leave-one-out matrices $\widetilde{\mathbf S}^{(-b)}$, $\widetilde{\mathbf H}^{(-b)}$ from the other $B-1$ batches. Every uncertainty $s(\cdot)$ below comes from the spread over the leave-one-out samples, Eq.~\eqref{eq:jackknife}.
\item \textbf{Directions.} Diagonalize $\widetilde{\mathbf S}$: eigenvalues $\tilde\lambda_1\ge\tilde\lambda_2\ge\dots$, eigenvectors $\mathbf u_q$. The energy at rank $r$ is $\widetilde E_r$, Eq.~\eqref{eq:Er}.
\item \textbf{Margin and contrasts.} Compute the margin $z_M$, Eq.~\eqref{eq:zM}, and, for each $q\ge2$ with $\tilde\lambda_q>0$, the contrast $\tilde d_q$, Eq.~\eqref{eq:dq}, and its error $s_q$.
\item \textbf{Marks.} Mark direction $q$ if $|\tilde d_q|>z_Ms_q$, Eq.~\eqref{eq:mark}. Let $\mathcal P=\{1\}\cup\{q:\text{direction }q\text{ marked}\}$.
\item \textbf{Tests for a move} $p\to q$. Drop $D=\widetilde E_p-\widetilde E_q$, bias-corrected $D_{\rm bc}$, Eq.~\eqref{eq:Dbc}, errors $s_D$ and $s_E(p)$. The move is \emph{resolved} if $D_{\rm bc}>z_Ms_D$, Eq.~\eqref{eq:resolved}, and \emph{quiet} if $s_D\le s_E(p)$, Eq.~\eqref{eq:quiet}.
\item \textbf{Energy descent.} Start at $p=1$ and repeat. (a) Move to the next rank of $\mathcal P$ if that move is resolved or quiet. (b) Otherwise, jump to the first later rank of $\mathcal P$ whose move from $p$ is resolved. (c) Otherwise, stop.
\end{enumerate}
\textbf{Output:} the rank $r=p$, the energy $\widetilde E_r$, Eq.~\eqref{eq:Er}, and the state $\mathbf c_r$ (Sec.~\ref{sec:why}).\vspace{3pt}
\hrule
\end{minipage}
\end{algorithm}

Section~\ref{sec:cutoff_misses} showed that a direction can lower the energy in two ways, through its own energy, measured by the contrast $\tilde d_q$, and through its coupling $\tilde b_q$ to the current state, and that noise can produce either. STAIR therefore compares both with their noise, in two stages. It first marks the directions whose energy contrast is larger than its noise (this section), and then moves up through the ranks they give, testing the energy drop at each step (Sec.~\ref{sec:climb}). Algorithm~\ref{alg:stair} lists the steps, and Fig.~\ref{fig:mechanism}(c) shows them on one calculation.

STAIR needs the data split into $B$ batches with independent shots, each giving an estimate of every lag. Any measurement scheme for $h(k)$ can be split in this way. The scheme changes the size of the Hamiltonian noise, and so the jackknife errors, but STAIR is the same for every scheme. For each batch $b$, we average the lags over the other $B-1$ batches, build the leave-one-out matrices $\widetilde{\mathbf S}^{(-b)}$ and $\widetilde{\mathbf H}^{(-b)}$ from them, and recompute every quantity from these matrices, including the eigenvectors $\mathbf u_q$, which are then those of $\widetilde{\mathbf S}^{(-b)}$. For a quantity $t$ with leave-one-out values $t^{(-b)}$ and their mean $\bar t$, the delete-one-batch (jackknife) standard error is~\cite{Efron1981}
\begin{equation}
s(t)=\left[\frac{B-1}{B}\sum_{b=1}^{B}\left(t^{(-b)}-\bar t\right)^2\right]^{1/2}.
\label{eq:jackknife}
\end{equation}

A direction $q\ge2$ is marked if its energy contrast is larger than its noise by a margin. The contrast $\tilde d_q$ of Eq.~\eqref{eq:dq} is $\tilde\lambda_q$ times the difference between the energy of $\mathbf u_q$ alone and the current energy $\widetilde E_{q-1}$, and its noise is the jackknife error $s_q=s(\tilde d_q)$. Because $\tilde d_q$ is recomputed in every leave-one-out sample, $s_q$ contains the Hamiltonian noise along $\mathbf u_q$, which an overlap cutoff does not see (Sec.~\ref{sec:cutoff_misses}), together with the overlap noise and the rotation of $\mathbf u_q$ between samples, so no separate bound on the overlap noise is needed. Only $q$ with $\tilde\lambda_q>0$ are tested, because the energy at rank $q$, Eq.~\eqref{eq:Er}, is defined only when $\tilde\lambda_q>0$. Direction $q$ is then marked if
\begin{equation}
|\tilde d_q|>z_Ms_q,
\label{eq:mark}
\end{equation}
where $z_M$ is the margin. Either sign of $\tilde d_q$ counts, because with a positive contrast the coupling can still lower the energy, as Sec.~\ref{sec:cutoff_misses} showed.

The margin $z_M$ sets how often noise alone gives a mark. If the exact contrast is zero, $\tilde d_q$ is approximately Gaussian with standard deviation $s_q$, and it passes the test with probability $2[1-\Phi(z_M)]$, where $\Phi$ is the standard normal distribution function. There are $M-1$ contrasts to test, each with two signs, so we set the probability of each one-sided test to $0.05/[2(M-1)]$,
\begin{equation}
z_M=\Phi^{-1}\!\left(1-\frac{0.05}{2(M-1)}\right).
\label{eq:zM}
\end{equation}
By the Bonferroni (union) bound, the probability that noise alone marks any contrast that is exactly zero is then at most $5\%$. This is approximate, because $\tilde d_q$ is only approximately Gaussian and $s_q$ is estimated from only $B$ leave-one-out values (however, $\tilde d_q/s_q$ approaches a Gaussian as the number of batches increases). For data with few batches, Appendix~\ref{app:student} replaces $z_M$ by a larger margin from the Student $t$ distribution, which accounts for the uncertainty of $s_q$. For $M=16$, $32$ and $64$, $z_M=2.94$, $3.15$ and $3.35$, and STAIR gives nearly the same results for any level from $1\%$ to $20\%$ in place of $5\%$ (Appendix~\ref{app:constants}).

We call rank $q$ a marked rank when direction $q$ is marked. STAIR returns either rank 1 or a marked rank, and we collect these ranks in the set $\mathcal P=\{1\}\cup\{\text{marked ranks}\}$.

\subsection{STAIR: moving up through the marked ranks}
\label{sec:climb}

The marks test only the first way of lowering the energy, through the contrast $\tilde d_q$. Section~\ref{sec:cutoff_misses} showed that the coupling $\tilde b_q$ to the current state can also lower the energy, and that noise in the coupling can lower it as much as a real gain does. STAIR therefore chooses the rank from the energy drop itself. Starting at rank 1, it moves up through the marked ranks only when the energy drop is larger than its noise, or when the move adds no more noise than the current energy already has. Appendix~\ref{app:walks} compares this with stopping at the end of the first run of marks or at the last mark, which gives large errors that testing each move avoids.

For a move from rank $p$ to rank $q>p$, the energy drop is $D=\widetilde E_p-\widetilde E_q$. Because the rank-$p$ problem is contained in the rank-$q$ problem, $D\ge0$ even when what is added is pure noise, and the question is whether $D$ is larger than what noise alone produces. The part of $D$ that comes from noise grows with the noise variance, so it is slightly larger in each leave-one-out sample, which uses only $B-1$ batches. The jackknife bias correction~\cite{Quenouille1956},
\begin{equation}
D_{\rm bc}=B\,D-(B-1)\,\overline{D^{(-b)}},
\label{eq:Dbc}
\end{equation}
removes this part, which scales as $1/N$. For example, if noise alone produces a drop of $25/n$~mHa from $n$ batches, then $D=1.000$~mHa, every leave-one-out drop is $1.042$~mHa, and $D_{\rm bc}=0$. A real drop of $3$~mHa with the same noise gives $D=4.000$~mHa, leave-one-out drops of $4.042$~mHa, and $D_{\rm bc}=3.0$~mHa.

STAIR accepts a move in two cases. The first is a real drop. A drop is real if it is larger than its noise by the same margin as the marks,
\begin{equation}
D_{\rm bc}>z_Ms_D,
\label{eq:resolved}
\end{equation}
where $s_D$ is the jackknife error of $D$, and we then call the move resolved. Each rank of $\mathcal P$ is tested for a resolved drop at most once, so there are at most $M-1$ such tests, as for the marks, and we use the same margin.

Requiring every move to be resolved would stop STAIR at the first rank that adds little, even when useful ranks lie further on. The second case avoids this: a move whose drop is not resolved costs little even if the drop is only noise. By Eq.~\eqref{eq:twolevel}, when $\tilde d_q>0$, noise in the coupling lowers the reported energy by about $|\tilde b_q|^2/\tilde d_q$, and the returned state then contains part of $\mathbf u_q$, whose energy lies above the current energy, so its exact energy rises by about the same amount. A drop that is not resolved is at most a few $s_D$, so such a move costs at most of order $s_D$. The move is quiet if
\begin{equation}
s_D\le s_E(p),
\label{eq:quiet}
\end{equation}
where $s_E(p)$ is the jackknife error of $\widetilde E_p$, so that this cost is no larger than the uncertainty that the current energy already has. A move that is neither resolved nor quiet is refused.

STAIR starts at $p=1$ and moves up through $\mathcal P$ as in step 6 of Algorithm~\ref{alg:stair}. When the move to the next marked rank is refused, STAIR can still jump to a later marked rank, but only if that drop is resolved, because the jump brings back what was just refused. It lets STAIR cross ranks that add little alone but together give a resolved drop. Appendix~\ref{app:walks} follows two such energy descents. The rank $r$ that STAIR returns is the rank that any cutoff between $\tilde\lambda_{r+1}$ and $\tilde\lambda_r$ would give, so STAIR is ordinary thresholding with a cutoff chosen by these tests.

\section{Results on simulated molecules}
\label{sec:results}

\subsection{Simulation methodology}
\label{sec:methods}

We test STAIR on classically simulated QKSD calculations (Table~\ref{tab:systems}). Section~\ref{sec:benchmark} tests STAIR on 4{,}893 benchmark molecules, built from eight structural templates with atoms from H to Cl, many of them stretched far from equilibrium (Appendix~\ref{app:systems}). None of them was used to develop STAIR, so the benchmark compares STAIR with the other rules on systems that no rule was tuned on. Section~\ref{sec:illustrative} then shows STAIR on six common molecules. Molecular Hamiltonians are built with PySCF and OpenFermion~\cite{Sun2018,Sun2020,McClean2020} and mapped to qubits with the Jordan--Wigner transformation~\cite{Jordan1928}. The molecular reference is the restricted Hartree--Fock determinant, and the target is the lowest eigenstate in the symmetry sector of the reference whose weight in the reference exceeds $10^{-10}$. The noiseless $c(k)$ and $h(k)$ are computed by exact time evolution, so there is no Trotter error. Each calculation then simulates one run of all the measurements, which gives one pair of measured matrices $\widetilde{\mathbf H}$, $\widetilde{\mathbf S}$ and so one noisy GEVP. Every calculation uses the time step $\tau=\pi/W$, where $W$ is the width of the spectrum populated by the reference, and $B=25$ batches. Each part of $c(k)$ is the mean of $N=Bn_c$ shots, and each part of $h(k)$ is measured with $n_h$ shots per batch, set from $n_c$ as described in Appendix~\ref{app:systems}. Any $B$ from 10 to 100 gives nearly the same results (Appendix~\ref{app:constants}).

\begin{table}[!htb]
\caption{Systems and settings of the calculations of Sec.~\ref{sec:results}. Numbers in parentheses are stretch factors. $p_0$ is the weight of the target state in the reference, and $n_c$ the number of Hadamard-test shots per batch ($B=25$) for each real or imaginary part of $c(k)$. All calculations use $\tau=\pi/W$, and only those in which the best achievable rank reaches chemical accuracy are kept.}
\begin{ruledtabular}
\begin{tabular}{lccccc}
System & $p_0$ & Qubits & $M$ & $n_c$ & Calculations \\
\hline
H$_2$O (1.5) & 0.84 & 12 & 32 & $10^6$ & 996 \\
CO (1.5) & 0.54 & 16 & 64 & $10^6$ & 732 \\
CH$_4$ (1.5) & 0.78 & 16 & 48 & $10^5$ & 792 \\
N$_2$ (1.5) & 0.60 & 16 & 64 & $10^5$ & 580 \\
NH$_3$ (1.0) & 0.97 & 14 & 16 & $10^5$ & 536 \\
LiH (1.0) & 0.97 & 10 & 16 & $10^4$ & 493 \\
Benchmark & 0.01--1 & 10--20 & 8--64 & $10^3$--$10^6$ & 57{,}402 \\
\end{tabular}
\end{ruledtabular}
\label{tab:systems}
\end{table}

We grade each rule by two quantities. The first is the error of the energy it reports. The reported energy is $\widetilde E_r$ of Eq.~\eqref{eq:Er}, the lowest eigenvalue of the projected GEVP at the returned rank, and its error is $e=\widetilde E_r-E_0$, where $E_0$ is the exact energy of the target state, from exact diagonalization. We write $x=e/e_{\rm target}$, where the accuracy target $e_{\rm target}$ is chemical accuracy, $1.6$~mHa. The second quantity is the infidelity $I=1-F$ of the returned state, where $F$ is the squared overlap of the normalized state $\sum_nc_n\ket{\phi_n}$ with the target eigenspace. The infidelity is the weight of the returned state outside the target, so it tells how close the state that a rule returns is to the target state. We give it in percent.

All rules compared here are thresholding rules: each keeps the $r$ eigenvectors of $\widetilde{\mathbf S}$ with the largest eigenvalues and solves the same projected problem, Eq.~\eqref{eq:Er}, and they differ only in how $r$ is chosen. All rules receive the same $\widetilde{\mathbf S}$ and $\widetilde{\mathbf H}$. The joint-bound cutoff with the exact $\lVert\hat H\rVert$ needs an exact eigensolve, so we also run it with $\lambda$ in place of $\lVert\hat H\rVert$, where $\lambda$ is the sum of the absolute Pauli coefficients of $\hat H$. This version is not a published formula, and we show both. As a reference, we also give the best achievable rank, the rank whose state has the highest fidelity with the target. It gives the best state that thresholding can return from the measured matrices. Finding it needs the exact target state, so it is not a rule. We use only calculations in which the best achievable rank reaches chemical accuracy, so that when a rule misses it, the cause is the rank the rule chose and not the Krylov space.

For the energy, we use three numbers. The success rate $P(|x|\le1)$ is the fraction of calculations in which a rule reaches chemical accuracy. The fraction with $|x|>100$ counts catastrophic errors, two orders of magnitude above chemical accuracy. The fraction with $x<-1$ counts false low roots: a noiseless projected energy never lies below $E_0$, so such an energy comes from noise. For the state, we use the infidelity $I$. Table~\ref{tab:main} gives further measures, defined in its caption.

\begin{figure*}[!t]
\centering
\includegraphics[width=\textwidth]{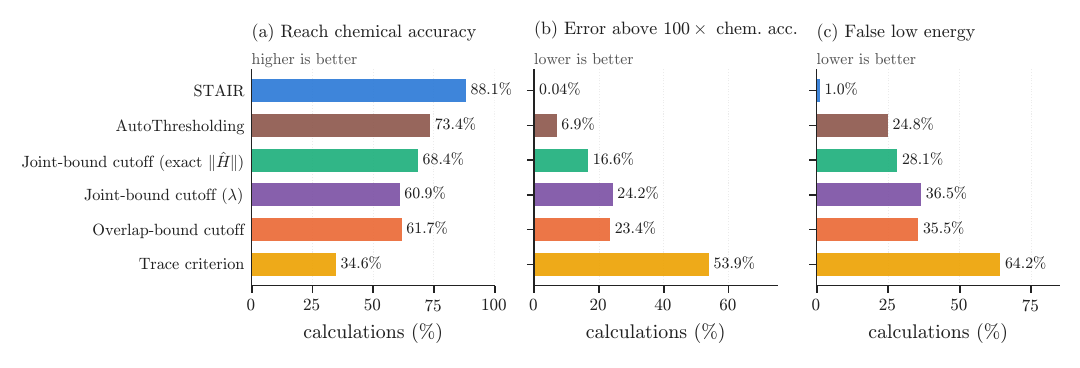}
\caption{Success and failure rates of each rule on 57{,}402 noisy QKSD calculations of 4{,}893 benchmark molecules: percentage of calculations that (a) reach chemical accuracy, (b) have an energy error above one hundred times chemical accuracy, and (c) give an energy more than chemical accuracy below $E_0$. STAIR reaches chemical accuracy most often and almost never gives a catastrophic error or a false low root.}
\label{fig:headline}
\end{figure*}

\begin{table*}[t]
\caption{Thresholding rules on the 57{,}402 calculations of 4{,}893 benchmark molecules, with $x=e/(1.6~\mathrm{mHa})$ and the infidelity $I$ in percent. Success is $P(|x|\le1)$ in percent, p90 is the 90th percentile (the error that $90\%$ of the calculations do not exceed), and ES90 is the expected shortfall~\cite{Acerbi2002} (the mean $|x|$ of the worst $10\%$ of calculations). $I\le10\%$ gives the percentage of calculations whose returned state is close to the target. The columns $|x|>100$, $x<-1$ and $I>90\%$ give numbers of calculations, and $I>90\%$ counts returned states with almost no weight on the target.}
\begin{ruledtabular}
\begin{tabular}{lcccccccccc}
 & \multicolumn{6}{c}{Energy} & \multicolumn{4}{c}{Infidelity} \\
\cline{2-7}\cline{8-11}
Rule & Median $|x|$ & Success & $|x|>100$ & $x<-1$ & p90 & ES90 & Median & $I\le10\%$ & $I>90\%$ & p90 \\
\hline
STAIR & 0.406 & 88.1 & 24 & 585 & 1.15 & 8.49 & 0.042 & 95.0 & 60 & 2.58 \\
Overlap-bound cutoff~\cite{Lee2024} & 0.678 & 61.7 & 13{,}415 & 20{,}372 & 615 & 1{,}670 & 0.322 & 66.5 & 16{,}396 & 100 \\
Joint-bound cutoff (exact $\lVert\hat H\rVert$)~\cite{Kanasugi2025} & 0.577 & 68.4 & 9{,}526 & 16{,}145 & 303 & 1{,}030 & 0.178 & 73.5 & 12{,}453 & 100 \\
Joint-bound cutoff ($\lambda$) & 0.692 & 60.9 & 13{,}869 & 20{,}929 & 649 & 1{,}740 & 0.348 & 65.7 & 16{,}868 & 100 \\
Trace criterion~\cite{Getelina2024} & 185 & 34.6 & 30{,}938 & 36{,}830 & 3{,}160 & 8{,}390 & 99.6 & 38.2 & 32{,}964 & 100 \\
AutoThresholding~\cite{Epperly2022} & 0.535 & 73.4 & 3{,}957 & 14{,}255 & 39.4 & 263 & 0.169 & 80.7 & 6{,}735 & 97.4 \\
Best achievable rank & 0.357 & 100 & 0 & 0 & 0.836 & 0.917 & 0.027 & 96.6 & 31 & 1.42 \\
\end{tabular}
\end{ruledtabular}
\label{tab:main}
\end{table*}

\subsection{Benchmarking STAIR against other thresholding methods}
\label{sec:benchmark}

\begin{figure*}[!t]
\centering
\includegraphics[width=\textwidth]{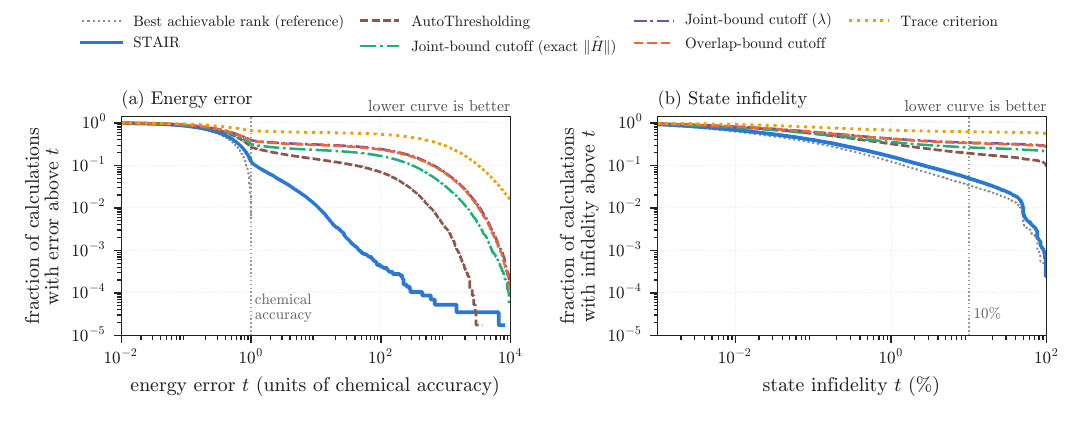}
\caption{Error distributions of each rule on the benchmark molecules: fraction of calculations with (a) an energy error above $t$, in units of chemical accuracy, and (b) a state infidelity above $t$. Up to about 2{,}800 times chemical accuracy, STAIR has the fewest calculations with an energy error above $t$.}
\label{fig:benchmark}
\end{figure*}

\begin{figure*}[!t]
\centering
\includegraphics[width=\textwidth]{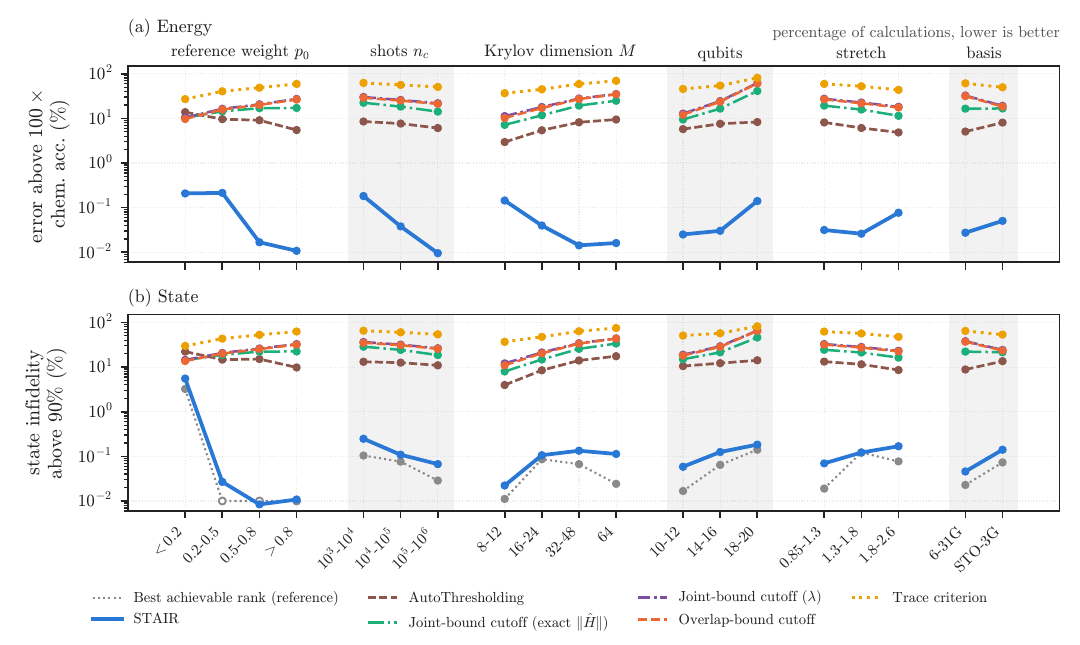}
\caption{Large errors of each rule on the benchmark molecules, with the calculations grouped by $p_0$, $n_c$, $M$, number of qubits, stretch factor and basis: percentage of calculations with (a) an energy error above one hundred times chemical accuracy and (b) a state infidelity above $90\%$. Open markers on the bottom axis mark groups with no such calculation. The best achievable rank never exceeds chemical accuracy, so it appears only in (b). STAIR has the fewest large errors in every group.}
\label{fig:strata}
\end{figure*}

\begin{figure*}[!t]
\centering
\includegraphics[width=\textwidth]{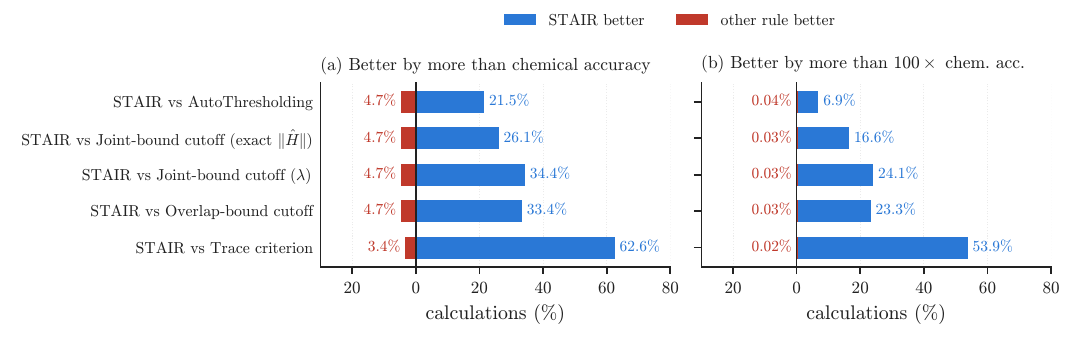}
\caption{STAIR against each other rule on the same calculations of the benchmark molecules: percentage of calculations in which STAIR (blue) or the other rule (red) has the smaller energy error by more than (a) chemical accuracy and (b) one hundred times chemical accuracy. When STAIR wins, it often wins by a large margin, and when it loses, it loses by a small one.}
\label{fig:paired}
\end{figure*}

On the benchmark molecules, STAIR reaches chemical accuracy most often and almost never gives a catastrophic error or a false low root (Fig.~\ref{fig:headline}). Table~\ref{tab:main} and Figs.~\ref{fig:headline}--\ref{fig:paired} compare the rules on 57{,}402 calculations of 4{,}893 benchmark molecules, summarized in Table~\ref{tab:systems} and described in Appendix~\ref{app:systems}. STAIR reaches chemical accuracy in $88.1\%$ of the calculations, against at most $73.4\%$ for the other rules. It gives a catastrophic error (above 160~mHa, one hundred times chemical accuracy) in only 24 calculations, compared to 3{,}957 for AutoThresholding, the best of the other rules. Figure~\ref{fig:benchmark}(a) shows that this is true for errors of almost any size: up to about 2{,}800 times chemical accuracy, the curve of STAIR lies below those of all other rules. Even in its worst $10\%$ of calculations, the mean error of STAIR is $8.5$ times chemical accuracy, against 263 or more for the other rules (Table~\ref{tab:main}). It gives a false low root, an energy more than chemical accuracy below $E_0$, in $1.0\%$ of the calculations, against $24.8\%$ to $64.2\%$ for the other rules [Fig.~\ref{fig:headline}(c)].

STAIR also returns better states [Fig.~\ref{fig:benchmark}(b)]. Its state is close to the target, with infidelity $\le10\%$, in $95.0\%$ of the calculations, against $38\%$ to $81\%$ for the other rules and close to the $96.6\%$ of the best achievable rank.

The advantage of STAIR holds in every group of calculations and grows with the Krylov dimension (Fig.~\ref{fig:strata}). In every group of reference weight, shot count, Krylov dimension, number of qubits, stretch and basis, STAIR has the fewest calculations above one hundred times chemical accuracy and the fewest with $I>90\%$, where it stays close to the best achievable rank. Its infidelity rises only for $p_0<0.2$, where the Krylov space itself gives a poor state, which no choice of rank can fix. The other rules fail more often as $M$ grows, whereas STAIR fails less often.

When STAIR wins against another rule, it often wins by a large margin, and when it loses, it loses by a small one (Fig.~\ref{fig:paired}). Compared on the same calculation, STAIR beats the other rules by more than one hundred times chemical accuracy in $7\%$ to $54\%$ of the calculations, while they beat it by that much in at most $0.04\%$. The infidelity shows the same picture (Appendix~\ref{app:systems}).

\subsection{STAIR on common molecules}
\label{sec:illustrative}

\begin{figure*}[!t]
\centering
\includegraphics[width=\textwidth]{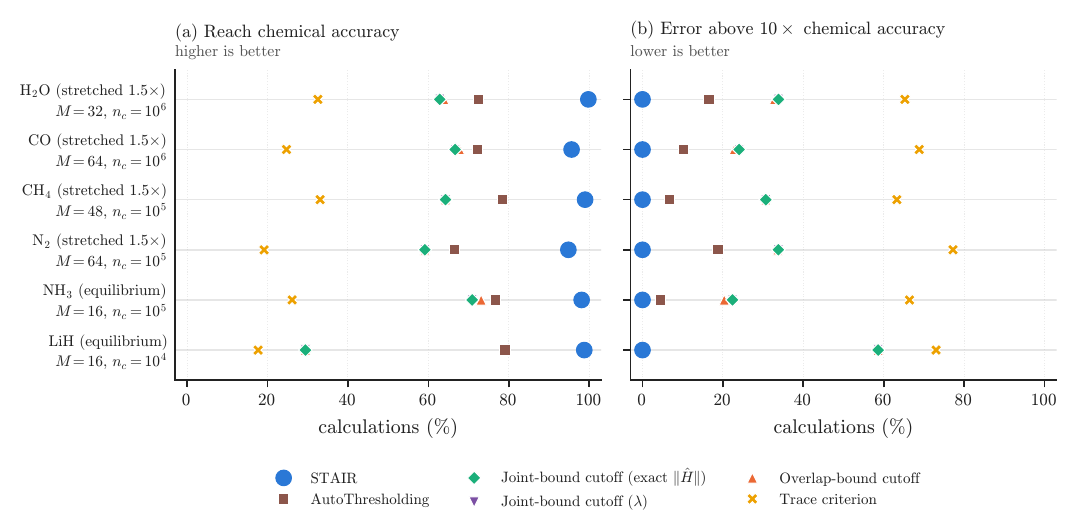}
\caption{Success and large-error rates of each rule on six common molecules in the STO-3G basis (Table~\ref{tab:systems}): percentage of the calculations of each molecule that (a) reach chemical accuracy and (b) have an energy error above ten times chemical accuracy. The markers of the overlap-bound and the two joint-bound cutoffs often coincide. STAIR almost always reaches chemical accuracy.}
\label{fig:illustrative}
\end{figure*}

Figure~\ref{fig:illustrative} shows STAIR on six common molecules in the STO-3G basis, with the 1s orbitals of the heavy atoms frozen: H$_2$O, CO, CH$_4$ and N$_2$ with every bond stretched to 1.5 times its experimental equilibrium length, and NH$_3$ and LiH at equilibrium. Each is run at one Krylov dimension and shot count with 1{,}000 calculations, of which we keep those in which the best achievable rank reaches chemical accuracy (Table~\ref{tab:systems}). STAIR reaches chemical accuracy in $95\%$ to $99.8\%$ of the calculations on every molecule and never exceeds ten times chemical accuracy. The best of the other rules, AutoThresholding on every molecule, reaches chemical accuracy in $67\%$ to $79\%$ of the calculations and exceeds ten times chemical accuracy in up to $19\%$. Appendix~\ref{app:real} gives the full error distributions.

\section{Demonstrating STAIR on data from a 57-qubit quantum processor}
\label{sec:hardware}

The calculations of Sec.~\ref{sec:results} contain only sampling noise. On a quantum device the gates are also noisy, and error mitigation, which removes part of this noise, adds errors of its own. To test STAIR on such data, we use the QKSD experiment of Yoshioka and co-workers on an IBM Heron processor~\cite{Yoshioka2025}, whose raw measurement counts are public. We take their experiment on the Heisenberg model $\hat H=\sum_{\langle ij\rangle}(X_iX_j+Y_iY_j+Z_iZ_j)$ on 56 sites of the heavy-hex lattice of the device, in the sector with one flipped spin, which ran on 57 qubits. This sector has 56 states. Its lowest energy is $E_0=47.32$ and its highest is 57, so the width of the spectrum is $W=9.7$, in units of the coupling between neighboring spins, which is 1. The experiment uses $M=10$ Krylov vectors and $N=150{,}000$ shots for each real and imaginary part of each lag $c(k)$. Appendix~\ref{app:hardware} gives the details. As in Sec.~\ref{sec:methods}, the error of the reported energy is $e=\widetilde E_r-E_0$, here in units of the coupling. Every number in this section comes from the measurements on the processor. We simulate no circuit and add no noise, and the only classical calculation is $E_0$, from exact diagonalization of $\hat H$ in this sector.
Together with the measured matrices, the authors published 960 bootstrap resamples~\cite{Efron1979} of them, and we use these to see how much the energy at each rank varies and where it becomes unstable (Sec.~\ref{sec:hw_ranks}). We then compare STAIR against each previously proposed rule on the experimentally measured matrices and check whether the rank each rule returns is stable (Sec.~\ref{sec:hw_rules}). Finally, we ask whether the errors of each rule lie mostly below $E_0$ (Sec.~\ref{sec:hw_signed}).

\subsection{Where the energy becomes unstable}
\label{sec:hw_ranks}

The measured matrices give one energy at each rank, but a repetition of the experiment would give slightly different matrices, and so a different energy at the same rank. The authors estimated this variation from their measured data. Each lag was measured with 300 random Pauli twirls~\cite{vandenBerg2023} (copies of the circuit with random Pauli gates added in pairs that cancel in the absence of noise), and the authors resampled these twirls 960 times and repeated their processing each time, which gives the 960 bootstrap resamples (Appendix~\ref{app:hardware}). We use these resamples exactly as published, and only to measure the errors of the rules. A rule never sees them when it chooses the rank, only the measured matrices.

\begin{figure}[!t]
\centering
\includegraphics[width=\columnwidth]{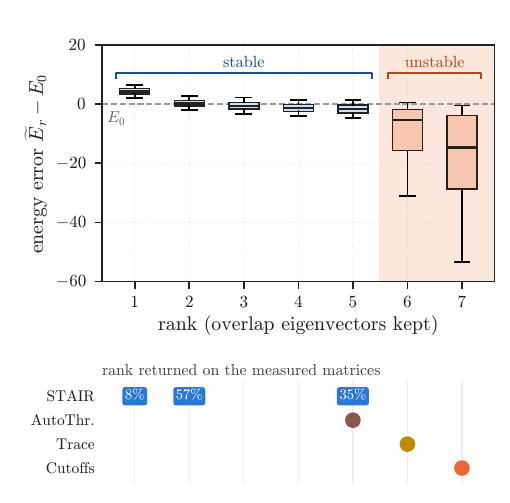}
\caption{Energy error at each rank and rank returned by each rule, for the 57-qubit hardware data of Ref.~\cite{Yoshioka2025}, a Heisenberg model on an IBM processor. Top: error over 960 bootstrap resamples, in units of the coupling. Boxes hold the middle $50\%$, whiskers reach from the 5th to the 95th percentile, and lines mark the medians. Bottom: for STAIR, the percentages give how often it returns each rank over 100 random divisions of the twirls into batches. The energy is stable up to rank 5 and falls far below $E_0$ from rank 6 on, where the trace criterion and the cutoffs stop.}
\label{fig:hardware}
\end{figure}

\begin{figure*}[!t]
\centering
\includegraphics[width=\textwidth]{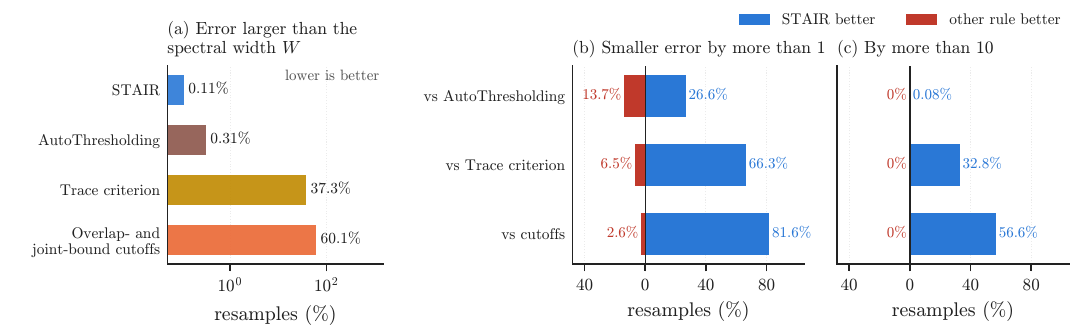}
\caption{Large errors and paired comparisons on the 57-qubit hardware data, over 960 bootstrap resamples, with STAIR run on 100 random batch divisions. (a) Percentage of resamples with $|e|>W$, the width of the spectrum. (b), (c) Percentage in which STAIR (blue) or the other rule (red) has the smaller $|e|$ by more than 1 and by more than 10. Errors are in units of the coupling. STAIR almost never has an error as large as the spectrum width.}
\label{fig:hw_rules}
\end{figure*}

Figure~\ref{fig:hardware} shows the errors at each fixed rank over the bootstrap resamples. Only seven eigenvalues of the measured $\widetilde{\mathbf S}$ are positive, so the measured matrices give no energy above rank 7, and no rule can return a higher rank. The ranks fall into two groups. At ranks 1 to 5, the energy changes little from one resample to the next and stays within a few units of $E_0$, and fewer than $0.5\%$ of the resamples have $|e|>W$. From rank 6 on, the energy falls far below $E_0$ and spreads widely, and at ranks 6 and 7, $37\%$ and $60\%$ of the resamples have $|e|>W$. The error that $90\%$ of the resamples do not exceed lies between 2.5 and 6.1 at ranks 1 to 5, and jumps to 26 at rank 6 and 45 at rank 7.

Ranks 1 to 5 therefore form the stable region, the instability begins sharply at rank 6, and ranks 6 and 7 fail, rank 7 more often. Within the stable region, rank 2 has the smallest errors, but this is known only in hindsight, from $E_0$ and the bootstrap resamples.

\subsection{The rank returned by each method}
\label{sec:hw_rules}

We now run each rule on the measured matrices, with the settings of Sec.~\ref{sec:results} and nothing tuned to these data. From rank 3 on, the energy lies about 2 below $E_0$, even in the stable region, which the authors attribute to noise that takes the state out of the one-particle sector~\cite{Yoshioka2025}. For STAIR, we first divide the 300 twirls in their measured order into $B=25$ batches of 12. STAIR and AutoThresholding then return rank 5, the trace criterion rank 6, and the overlap-bound and both joint-bound cutoffs rank 7. The cutoff chosen by the optimization routine in the public code of Ref.~\cite{Yoshioka2025} also keeps seven overlap eigenvectors on these data.

The bottom of Fig.~\ref{fig:hardware} places these ranks on the stability map. STAIR and AutoThresholding stop at the last rank before the instability, while the trace criterion and the cutoffs land in the unstable region. Rank 5 is not the rank with the smallest errors, but it is a defensible choice, made without $E_0$ or the bootstrap resamples.

STAIR estimates the noise of each energy with a jackknife over the batches, and grouping the twirls in their measured order is arbitrary. We therefore tested whether the rank of STAIR depends on this grouping, by repeating the analysis for 100 random divisions of the 300 twirls into 25 batches of 12. For each division, we run STAIR on the measured matrices, take the rank it returns, and compute the error at that rank on each of the 960 bootstrap resamples. The other rules do not use batches, so their ranks do not change. Over the 100 divisions, STAIR returns rank 2 in 57, rank 5 in 35 and rank 1 in 8. The rank thus depends on the division, but every rank that STAIR returns lies in the stable region of Fig.~\ref{fig:hardware}. Rank 2, which it returns most often, has the energy closest to $E_0$ on the measured data and the smallest errors over the bootstrap resamples.

Figure~\ref{fig:hw_rules} shows what these choices cost, with the errors of STAIR taken over all 100 divisions. An error larger than the width $W$ of the whole spectrum occurs in $0.11\%$ of the resamples for STAIR, against $0.31\%$ for AutoThresholding, $37\%$ for the trace criterion and $60\%$ for the cutoffs [Fig.~\ref{fig:hw_rules}(a)]. Panels (b) and (c) compare STAIR with each other rule on the same resample. Against the cutoffs and the trace criterion, STAIR wins by large margins and loses by small ones. It has the smaller error by more than 10 in $57\%$ and $33\%$ of the resamples, while the other rule is never better by more than 6.6. AutoThresholding also stops in the stable region on these data, so both rules have small errors. STAIR is better by more than 1 in $27\%$ of the resamples and worse in $14\%$, and its advantage comes from the divisions in which it returns rank 2. Table~\ref{tab:hardware} lists further quantities, and Appendix~\ref{app:hardware} shows the full distributions.

\begin{table}[!htb]
\caption{Errors of each rule on the 57-qubit hardware data, in units of the coupling, over 960 bootstrap resamples and 100 random batch divisions for STAIR. Factors in parentheses are relative to STAIR. The last two rows give the largest $|e|-|e_{\rm S}|$ and $|e_{\rm S}|-|e|$ on one resample, where $e_{\rm S}$ is the error of STAIR.}
\begin{ruledtabular}
\begin{tabular}{@{}lcccc@{}}
 & STAIR & Overlap, & Trace & Auto- \\
 & & joint & criterion & Thresholding \\
\hline
Median $|e|$ & 1.36 & 14.8 & 5.29 & 1.68 \\
\noalign{{\color{black!20}\hrule height 0.3pt}}
p90 & 3.90 & 45.0 & 26.0 & 4.10 \\
\noalign{{\color{black!20}\hrule height 0.3pt}}
$|e|>W$ & $0.11\%$ & $60.1\%$ & $37.3\%$ & $0.31\%$ \\
 & & ($550\times$) & ($341\times$) & ($2.9\times$) \\
\noalign{{\color{black!20}\hrule height 0.3pt}}
Mean $e$ & $-0.06$ & $-19.2$ & $-9.69$ & $-1.67$ \\
\noalign{{\color{black!20}\hrule height 0.3pt}}
$e<-3$ & $9.1\%$ & $78.9\%$ & $61.9\%$ & $23.9\%$ \\
\noalign{{\color{black!20}\hrule height 0.3pt}}
$e>3$ & $9.3\%$ & $0\%$ & $0.3\%$ & $0.4\%$ \\
\noalign{{\color{black!20}\hrule height 0.3pt}}
Max $|e|$ & 18.8 & 104.5 & 55.1 & 18.8 \\
\noalign{{\color{black!20}\hrule height 0.3pt}}
STAIR's max & -- & 103.9 & 54.8 & 16.7 \\
\quad win margin & & & & \\
\noalign{{\color{black!20}\hrule height 0.3pt}}
STAIR's max & -- & 5.84 & 6.53 & 7.66 \\
\quad loss margin & & & & \\
\end{tabular}
\end{ruledtabular}
\label{tab:hardware}
\end{table}

\subsection{False low energies}
\label{sec:hw_signed}

\begin{figure}[!t]
\centering
\includegraphics[width=\columnwidth]{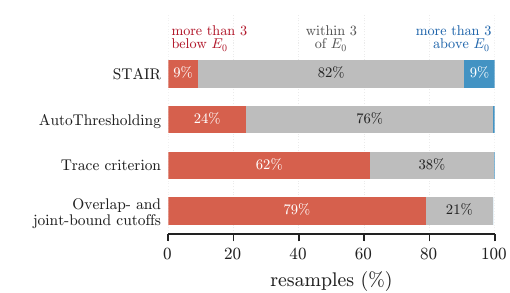}
\caption{Sign of the errors on the 57-qubit hardware data: percentage of the 960 bootstrap resamples with an energy more than 3 below $E_0$, within 3 of it, and more than 3 above it, in units of the coupling. The other rules often return energies far below $E_0$, while those of STAIR lie about as often far above $E_0$ as far below it.}
\label{fig:hw_signed}
\end{figure}

The large errors of unstable ranks are not random in sign. Noise divided by a small overlap eigenvalue gives roots below $E_0$ (Sec.~\ref{sec:cutoff_misses}), so a rule that keeps such directions should report energies that lie mostly below $E_0$. Figure~\ref{fig:hw_signed} sorts the energies into three groups: more than 3 below $E_0$, within 3 of it, and more than 3 above it, in units of the coupling, where 3 is about a third of the width of the spectrum. The energies of the cutoffs lie more than 3 below $E_0$ in $79\%$ of the resamples, those of the trace criterion in $62\%$ and those of AutoThresholding in $24\%$, and almost never more than 3 above it. Those of STAIR lie more than 3 below $E_0$ in $9\%$ and more than 3 above it in $9\%$, so they are not shifted to either side. Most of its energies more than 3 above $E_0$ come from the divisions that return rank 1, whose energy lies above $E_0$ (Fig.~\ref{fig:hardware}). Appendix~\ref{app:hardware} shows the full distribution of the signed errors.

STAIR thus largely removes the strong false low bias of the other rules. On these data STAIR does both things it was built to do. From the measured data alone, it stops inside the stable region for every division into batches that we tried, and it avoids the deep false low energies of the unstable ranks that the trace criterion and the cutoffs enter.

\section{Conclusion}
\label{sec:conclusion}

In this paper, we proposed a new robust and accurate method, STAIR, for choosing the thresholding cutoff for a noisy QKSD calculation. An overlap cutoff controls the denominator of the energy of each direction but not the Hamiltonian noise in its numerator, so a direction above the overlap noise can still produce a root below $E_0$, and none of the published thresholding methods tests the energy of each direction against its own noise.

STAIR is a thresholding method that marks the overlap eigenvectors whose energy differs from the current energy by more than its noise. It then moves up through the marked ranks only when the energy drop is larger than its noise, or when the added overlap eigenvectors bring in no more noise than the current energy already carries. Both tests estimate the noise with a jackknife: the measurements are split into batches, each energy is recomputed with one batch left out at a time, and the spread of these energies gives its noise. The noise is thus measured from data already collected, without a noise model. STAIR also provides an error bar on the energy that it returns, an estimate of how much that energy would change if the measurements were repeated.

On 57{,}402 noisy QKSD calculations of 4{,}893 benchmark molecules with 10--20 qubits, STAIR reaches chemical accuracy in $88.1\%$ of the calculations, against $73.4\%$ for AutoThresholding, the best of the previously proposed methods, and its error exceeds 160~mHa (one hundred times chemical accuracy) in only 24 calculations, 165 times fewer than for AutoThresholding. On data from the QKSD experiment of Ref.~\citenum{Yoshioka2025} on 57 qubits of an IBM quantum processor, with gate noise and error mitigation, STAIR gives an error larger than the width of the whole spectrum less often than every other method, and only $9\%$ of its energies lie more than three coupling units below $E_0$, compared to $24\%$ to $79\%$ for the other thresholding methods. These results, and those on spin and lattice models (Appendix~\ref{app:spin}), come from the same settings of STAIR, with nothing tuned to any of the data. None of the other methods keeps its large errors rare on the simulated molecules, the spin and lattice models and the hardware data together, whereas STAIR does so on all three without knowing in advance whether the Hamiltonian noise or the overlap noise dominates.

Other approaches change the matrices or the basis instead of choosing the rank (Appendix~\ref{app:other}), and better-conditioned bases reduce or remove the need to threshold but change the quantum circuits~\cite{Stair2020,Asthana2025,Rammal2026}. STAIR keeps the standard QKSD GEVP and needs only the measurement batches. It uses no $E_0$, reference overlap, spectral width or target accuracy, and the only inputs it needs from the user are the number of batches and the false-mark probability that sets the error margin, $z_M$ (this paper used 25 batches and a $5\%$ false-mark probability). It gives nearly the same results for any number of batches from 10 to 100 and any false-mark probability from $1\%$ to $20\%$, so it needs essentially no tuning (Appendix~\ref{app:constants}).

STAIR has a few limitations. It does not guarantee a small error and is not a variational bound: a Bonferroni level with jackknife errors is an approximate test, not a certificate. Its tests see only noise that varies between batches, so errors shared by all batches are not detected. Like every thresholding method, STAIR keeps the directions in order of decreasing overlap eigenvalue, so an unresolved direction is kept whenever a resolved direction with a smaller overlap eigenvalue is kept. Its rank can also depend on how the measurements are divided into batches, although on the hardware data every rank it returned was in the stable region (Sec.~\ref{sec:hardware}). Finally, with few shots or a reference with little weight on the target state, the energy changes of useful directions might not be larger than their noise, and STAIR might then stop early.

More broadly, STAIR shows that the cutoff of a noisy generalized eigenvalue problem can be chosen from the measured data themselves, by testing the energy of each direction and each drop in the energy against their own noise, estimated with a jackknife over the measurement batches. The same test can make the energies of other subspace methods more reliable at no extra measurement cost, wherever their Hamiltonian and overlap matrices are measured separately. One example is quantum subspace expansion~\cite{McClean2017}, where thresholding the noisy overlap matrix can also lose excited states~\cite{Kwao2026}. By largely removing a central obstacle to QKSD on quantum computers, STAIR brings it a step closer to quantum advantage in ground-state energy estimation.

\begin{acknowledgments}
This material is based upon work supported by the U.S. National Science Foundation through the Quantum Leap Challenge Institute PRACTIQAL, under Award No. 2552449. 
We thank the authors of Ref.~\citenum{Yoshioka2025} for making their hardware data openly available, which made the analysis of Sec.~\ref{sec:hardware} possible. 
\end{acknowledgments}

\section*{Data availability}
The code and data needed to reproduce the figures, tables, and numerical results in this paper are publicly available at \url{https://github.com/tus-jain/STAIR-QKSD}. The hardware data analyzed in Sec.~\ref{sec:hardware} are from the experiment of Ref.~\citenum{Yoshioka2025} and are publicly available at \url{https://doi.org/10.5281/zenodo.15199521}.

\section*{AI Use Disclosure}
The authors used generative AI tools (Claude Opus 5.5 and OpenAI Sol 5.6) to assist with writing and debugging the numerical code, searching the literature, and improving the grammar and wording of the text. The authors reviewed, verified, and revised the AI-assisted content, and take full responsibility for this work.

\appendix

\section{Why STAIR tests the energy descent}
\label{app:walks}

\begin{figure*}[!t]
\centering
\includegraphics[width=\textwidth]{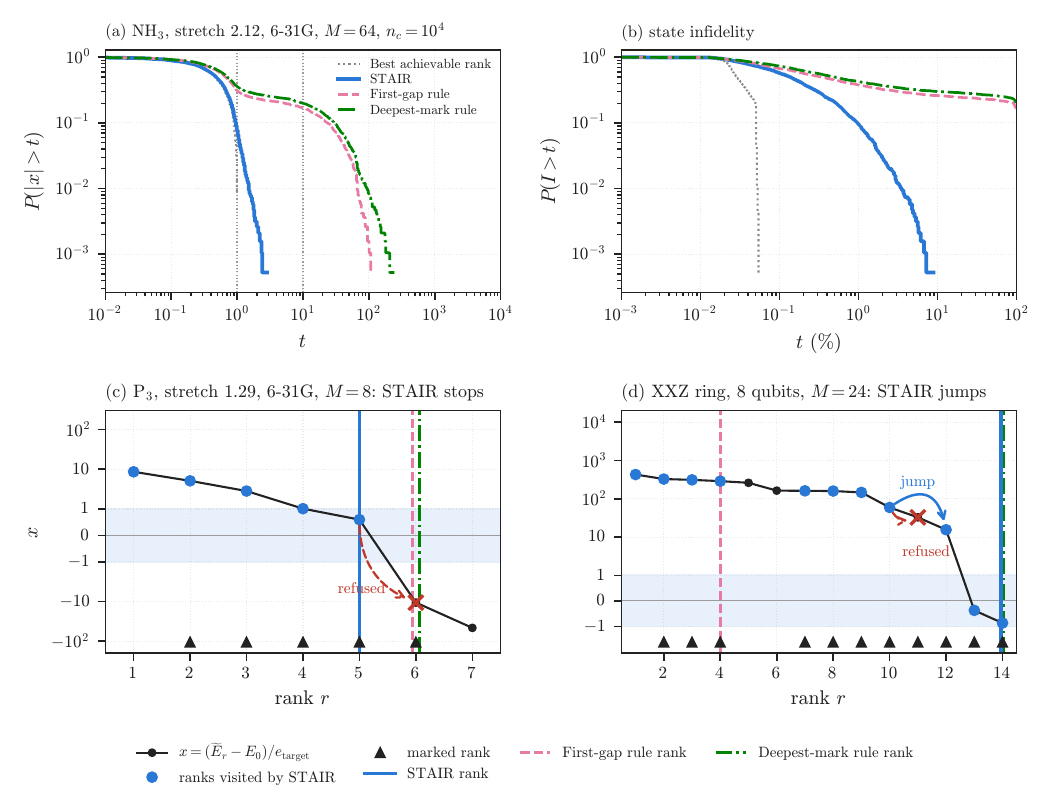}
\caption{STAIR against two simpler rules that use the same marks, Eq.~\eqref{eq:mark}. (a,b) Fraction of the 1{,}905 kept NH$_3$ calculations with (a) $|x|>t$ and (b) infidelity $I>t$. (c,d) Energy descents chosen by STAIR on one molecular and one spin calculation from the benchmark. The vertical axis is logarithmic except between $-1$ and $1$, and the shaded band is $|x|\le1$.}
\label{fig:walks}
\end{figure*}

This appendix shows why STAIR tests the energy drop instead of choosing the rank from the marks alone. We compare it with the two simplest rules that use the marks alone. The first-gap rule stops at the end of the unbroken run of marks that starts at rank 2, and the deepest-mark rule stops at the last mark. For example, if ranks 2, 3, 5 and 6 are marked and rank 4 is not, the first-gap rule returns rank 3 and the deepest-mark rule rank 6. Figure~\ref{fig:walks}(a,b) compares STAIR with these two rules on one molecule, and Fig.~\ref{fig:walks}(c,d) follows the descent step by step on two calculations. At the end, we also compare STAIR with a rule that chooses the rank with the lowest energy plus error bar.

STAIR, the first-gap rule and the deepest-mark rule use the same marks and differ only in how they turn the marks into a rank. Figure~\ref{fig:walks}(a,b) compares them on NH$_3$ with its bonds stretched by a factor of 2.12. As in Fig.~\ref{fig:benchmark}, a lower curve means fewer calculations with large errors. The curves of both simple rules stay high beyond ten times chemical accuracy, whereas that of STAIR falls to zero before it. STAIR reaches chemical accuracy in $92.5\%$ of the calculations, against $69.3\%$ for the first-gap rule and $64.5\%$ for the deepest-mark rule. Both simple rules miss for the same reason: they keep a marked direction whose energy drop is noise and report an energy below $E_0$, and STAIR refuses these moves. Over the whole benchmark, the first-gap rule reaches chemical accuracy about as often as STAIR but has about five times as many errors above one hundred times chemical accuracy, and in the spin and lattice models the deepest-mark rule reaches the target accuracy slightly more often than STAIR but gives about twice as many false low energies.

Figure~\ref{fig:walks}(c,d) follows two energy descents selected by STAIR. Taking the smallest $M$ first, (c) is the first molecular calculation in which STAIR makes at least two moves, refuses a move to a marked rank and reaches chemical accuracy while the deepest-mark rule exceeds ten times chemical accuracy, and (d) is the first spin or lattice calculation in which STAIR jumps and reaches chemical accuracy while the first-gap rule misses it. Black gives the error at each rank, triangles the marked ranks, and blue dots the ranks that STAIR visits. In (c), a calculation for P$_3$, ranks 2--6 are marked. STAIR moves up to rank 5, where its energy is within chemical accuracy. The move to rank 6 lowers the energy by about eleven times chemical accuracy, but this drop is neither resolved from its noise nor quiet, so STAIR refuses it and returns rank 5. The drop was noise: at rank 6 the energy lies far below $E_0$. Both simple rules return rank 6, because ranks 2--6 form one run of marks.

In (d), a calculation for an XXZ ring, ranks 2--4 and 7--14 are marked. The first-gap rule stops at rank 4, the end of the first run of marks, about 290 times chemical accuracy above $E_0$. STAIR moves across the unmarked directions 5 and 6 to rank 10, refuses the move to rank 11, and jumps to rank 12, whose drop from rank 10 is resolved. It then moves to ranks 13 and 14 and returns rank 14, within chemical accuracy.

The two descents show what testing each move adds to the marks. Refusing a move whose drop is neither resolved nor quiet keeps STAIR from the false drop that both simple rules take in (c), and moving across unmarked directions and past a refused move lets STAIR reach the useful directions that the first-gap rule misses in (d).

Another simple rule weighs each energy against its noise without the marks or the tests of a move. It chooses the retained rank, and so the cutoff, as the rank $r$ with the lowest $\widetilde E_r+z_Ms_E(r)$, the energy plus its error bar, with the same margin $z_M$, Eq.~\eqref{eq:zM}. Like STAIR, it uses the energy at each rank and its noise, estimated with the same jackknife over the measurement batches, Eq.~\eqref{eq:jackknife}, so it also needs no extra measurements. Unlike STAIR, it does not test whether the energy of a direction or a drop in energy is resolved from its noise. It only adds the error bar to each energy and keeps the rank where this sum is lowest. On the 57{,}402 calculations of the benchmark molecules (Sec.~\ref{sec:benchmark}), it reaches chemical accuracy in $86.8\%$ of the calculations, against $88.1\%$ for STAIR. It exceeds ten times chemical accuracy slightly less often than STAIR, in 584 calculations against 658, but it exceeds one hundred times chemical accuracy in 46 against 24, and gives an energy more than chemical accuracy below $E_0$ in 683 against 585. On the 24{,}639 calculations of the spin and lattice models (Appendix~\ref{app:spin}), it reaches the target accuracy in $83.6\%$ of the calculations, against $85.1\%$ for STAIR.

STAIR does better because it tests each drop against the noise of the drop itself. The simple rule prefers a larger rank $q$ to a rank $p$ whenever $\widetilde E_p-\widetilde E_q>z_M[s_E(q)-s_E(p)]$, that is, whenever the drop is larger than $z_M$ times the difference of the two error bars. When the two ranks have error bars of similar size, this difference is close to zero, so the rule takes almost any drop, including one that is only noise. STAIR moves from $p$ to $q$ only if the bias-corrected drop $D_{\rm bc}$ is larger than $z_Ms_D$, where $s_D$ is the jackknife error of the drop itself, Eq.~\eqref{eq:resolved}, or if the move is quiet, Eq.~\eqref{eq:quiet}. Because the drop is the difference of the two energies, $s_D$ is never smaller than $|s_E(q)-s_E(p)|$, so STAIR refuses noisy drops that the simple rule can take.

\section{STAIR does not depend on its constants}
\label{app:constants}

\begin{figure*}[!t]
\centering
\includegraphics[width=\textwidth]{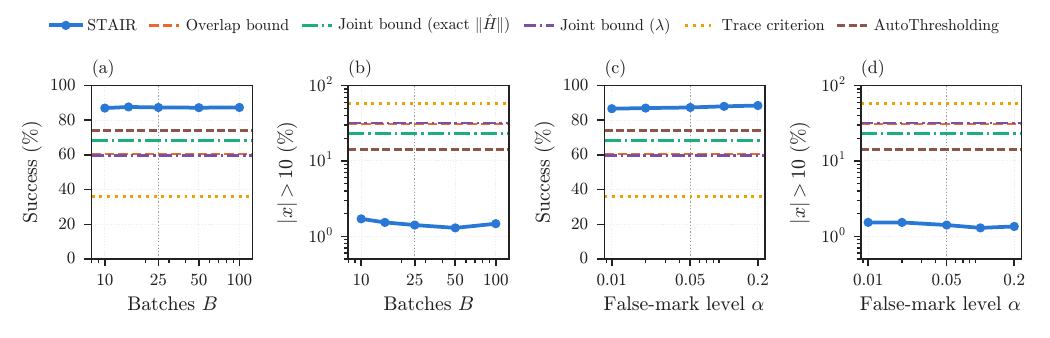}
\caption{Dependence of STAIR on its constants, on 1{,}699 new calculations for 287 benchmark molecules (Appendix~\ref{app:constants}). One constant is changed at a time: $B$ in (a), (b) and $\alpha$ in (c), (d). (a), (c) Success rate and (b), (d) percentage of calculations with $|x|>10$. Horizontal lines show the other rules and dotted lines the defaults.}
\label{fig:constants}
\end{figure*}

\begin{table*}[!t]
\caption{Error statistics of STAIR with one constant changed at a time, and of the other rules, on the calculations of Fig.~\ref{fig:constants}. The defaults are $B=25$ and $\alpha=5\%$.}
\begin{ruledtabular}
\begin{tabular}{lcccccc}
Rule & Success (\%) & $|x|>10$ & $|x|>100$ & $x<-1$ & $I\le10\%$ (\%) & $I>90\%$ \\
\hline
STAIR, default & 87.3 & 24 & 1 & 17 & 93.1 & 2 \\
\noalign{{\color{black!20}\hrule height 0.3pt}}
STAIR, $B=10$ & 87.0 & 29 & 1 & 21 & 93.1 & 2 \\
STAIR, $B=15$ & 87.6 & 26 & 0 & 15 & 93.2 & 1 \\
STAIR, $B=50$ & 87.2 & 22 & 0 & 18 & 93.3 & 1 \\
STAIR, $B=100$ & 87.3 & 25 & 0 & 19 & 93.2 & 1 \\
\noalign{{\color{black!20}\hrule height 0.3pt}}
STAIR, $\alpha=1\%$ & 86.6 & 26 & 0 & 14 & 93.0 & 2 \\
STAIR, $\alpha=2\%$ & 87.0 & 26 & 0 & 14 & 93.1 & 1 \\
STAIR, $\alpha=10\%$ & 88.0 & 22 & 1 & 17 & 93.2 & 2 \\
STAIR, $\alpha=20\%$ & 88.5 & 23 & 3 & 21 & 93.2 & 4 \\
\hline
Overlap-bound cutoff~\cite{Lee2024} & 60.6 & 528 & 406 & 618 & 63.5 & 494 \\
Joint-bound cutoff (exact $\lVert\hat H\rVert$)~\cite{Kanasugi2025} & 68.3 & 391 & 276 & 475 & 71.8 & 362 \\
Joint-bound cutoff ($\lambda$) & 59.6 & 544 & 425 & 635 & 62.8 & 509 \\
Trace criterion~\cite{Getelina2024} & 36.1 & 994 & 889 & 1{,}062 & 39.0 & 950 \\
AutoThresholding~\cite{Epperly2022} & 74.0 & 241 & 105 & 414 & 79.9 & 185 \\
\end{tabular}
\end{ruledtabular}
\label{tab:constants}
\end{table*}

STAIR has two constants: the number of batches $B=25$ and the false-mark level $\alpha=5\%$, the $0.05$ in Eq.~\eqref{eq:zM}. Both were fixed before the benchmark and were never tuned. This appendix shows that the results of STAIR depend little on them. Over a wide range of each constant, STAIR gives nearly the same success rate and tail on the benchmark molecules.

\paragraph{Calculations.} We draw 4{,}800 new calculations for 300 of the benchmark molecules of Sec.~\ref{sec:benchmark}, 16 per molecule, as in Appendix~\ref{app:systems} but with new random seeds. As there, we keep the calculations in which the best achievable rank reaches chemical accuracy, 1{,}699 calculations from 287 molecules. We change one constant at a time and keep the other at its default: $B\in\{10,15,25,50,100\}$ and $\alpha\in\{1,2,5,10,20\}\%$. When $B$ changes, the total number of shots $N$ stays fixed and is divided into $B$ batches. The measured matrices are therefore the same at every $B$, and only the jackknife errors change. The other rules use only these matrices and are run once.

\paragraph{Success and large errors.} Figure~\ref{fig:constants} and Table~\ref{tab:constants} give the results. Each column of Fig.~\ref{fig:constants} changes one constant. The blue line is STAIR, and the horizontal lines are the other rules, which do not use these constants. A flat blue line means that the result does not depend on the constant. At the defaults, STAIR reaches chemical accuracy in $87.3\%$ of these calculations, close to the $88.1\%$ of Table~\ref{tab:main}. When $B$ or $\alpha$ is varied, it reaches chemical accuracy in $87.0\%$--$87.6\%$ and $86.6\%$--$88.5\%$ of the calculations, respectively. The blue lines in Fig.~\ref{fig:constants}(a)--(d) are flat, and at every setting STAIR keeps a higher success rate and far fewer large errors than every other rule.

STAIR therefore needs no tuning. Any $B$ from 10 to 100 and any $\alpha$ in this range gives nearly the same results as in Sec.~\ref{sec:results}. For fewer than 10 batches, the margin of Appendix~\ref{app:student} is the more cautious choice.

\section{Student-$t$ margin for few batches}
\label{app:student}

The margin $z_M$ of Eq.~\eqref{eq:zM} treats the jackknife error $s_q$ as the exact standard deviation of $\tilde d_q$. With $B$ batches, $s_q$ is itself estimated from $B$ leave-one-out values, and its relative error is about $1/\sqrt{2(B-1)}$, which is $14\%$ at $B=25$ and $24\%$ at $B=10$. When the exact contrast is zero, the ratio $\tilde d_q/s_q$ then follows approximately a Student $t$ distribution with $B-1$ degrees of freedom~\cite{Tukey1958}, whose tails are wider than those of the normal distribution. The margin that keeps the false-mark probability at $5\%$ is then
\begin{equation}
t_{M,B}=F_{B-1}^{-1}\!\left(1-\frac{0.05}{2(M-1)}\right),
\label{eq:tMB}
\end{equation}
where $F_{B-1}$ is the distribution function of the Student $t$ distribution with $B-1$ degrees of freedom. It replaces $z_M$ in Eqs.~\eqref{eq:mark} and~\eqref{eq:resolved}, and it approaches $z_M$ as $B$ grows. For $M=16$, $t_{M,B}$ is $6.25$, $3.95$ and $3.26$ at $B=5$, 10 and 25, against $z_M=2.94$.

With the margin $z_M$, STAIR gives nearly the same results for any $B$ from 10 to 100 (Appendix~\ref{app:constants}), so we use $z_M$ throughout. With fewer batches, $s_q$ can come out too small by chance, and a contrast that is only noise can then pass the test. The margin $t_{M,B}$ is the more cautious choice for such data. It marks fewer directions and resolves fewer drops, so STAIR usually stops earlier.

\section{Comparator implementations}
\label{app:comparators}

\begin{table}[b]
\caption{Information used by each rule.}
\begin{ruledtabular}
\begin{tabular}{lccll}
Rule & $\widetilde{\mathbf S}$ & $\widetilde{\mathbf H}$ & Other input & Constants \\
\hline
STAIR & yes & yes & batches & level $0.05$ \\
Overlap-bound cutoff & yes & no & $M_S$ & none \\
Joint-bound cutoff & yes & no & counts, $\lVert\hat H\rVert$ or $\lambda$ & none \\
Trace criterion & yes & no & none & none \\
AutoThresholding & yes & yes & $\sigma$ & $\epsilon_0$, $\rho$ \\
\end{tabular}
\end{ruledtabular}
\label{tab:info}
\end{table}

Table~\ref{tab:info} lists the information that each rule uses.

\paragraph{Overlap-bound cutoff.} We use Eq.~(39) of Ref.~\cite{Lee2024}, Eq.~\eqref{eq:eps_ob}, and keep the eigenvectors of $\widetilde{\mathbf S}$ with $\tilde\lambda_q>\epsilon_{\rm OB}$.

\paragraph{Joint-bound cutoff.} We use Eq.~\eqref{eq:eps_jb} with the bounds $b_S$ and $b_H$ computed from the measurement counts, and with $\lVert\hat H\rVert$ the exact operator norm including the identity term, computed in the symmetry sector of the reference, as in the code of Ref.~\cite{Kanasugi2025}. Kanasugi and co-workers take this expression from Kirby's noise rate~\cite{Kirby2024}. Because $\lVert\hat H\rVert$ needs an exact eigensolve, we also run the rule with $\lambda$ in its place, which is not a published formula.
The bounds are those of the code of Ref.~\cite{Kanasugi2025},
\begin{equation}
\begin{split}
b_S&=\frac{2(M-1)\sqrt{2\ln2M}}{\sqrt{M_S}},\\
b_H&=\frac{2\left[\sqrt2\,(M-1)+1\right]\lambda\sqrt{\ln2M}}{\sqrt{M_H}},
\end{split}
\end{equation}
where $M_S=2(M-1)N$ and $M_H=(2M-1)Bn_h$ are the total numbers of overlap and Hamiltonian measurements, and $b_H$ bounds the noise of $\hat H$ without its identity term.

\paragraph{Trace criterion.} Getelina and co-workers keep the number of eigenvectors $r$ that minimizes $\big|\sum_{q\le r}\tilde\lambda_q-\mathrm{tr}\,\widetilde{\mathbf S}\big|$, with the eigenvalues in decreasing order~\cite{Getelina2024}. In QKSD the diagonal of $\widetilde{\mathbf S}$ is exactly 1, so $\mathrm{tr}\,\widetilde{\mathbf S}=M$, and the sum over all $M$ eigenvalues equals the trace. We therefore take the minimum over the ranks with $\tilde\lambda_r>0$, and the smaller rank in a tie. The rule then removes trailing directions whose positive eigenvalues balance the negative ones. When $\widetilde{\mathbf S}$ is positive definite, it keeps every direction.

\paragraph{AutoThresholding.} Algorithm SM3.1 of Epperly, Lin, and Nakatsukasa starts from a cutoff $\epsilon_0$, lowers it step by step, and stops when the relative energy change $|E-E'|/\min(|E|,|E'|)$ exceeds a tolerance $\rho$~\cite{Epperly2022}. The paper asks for a start that is ``conservative (but not comically large)'' and tests $\rho\in\{10^{-1},10^{-3},10^{-5}\}$, of which $\rho=10^{-3}$ gives the best results in their examples. It does not give a way to choose $\rho$ or $\epsilon_0$ for a new problem, and the authors note that the procedure does not find a near-optimal cutoff in every case. We use their settings: $\rho=10^{-3}$, the energies as the GEVP returns them, and the fixed cutoff of their numerical examples as the start, $\epsilon_0=25\sigma\lVert\widetilde{\mathbf S}\rVert$, where $\sigma$ is the noise level of the matrix entries. We take $\lVert\widetilde{\mathbf S}\rVert=\tilde\lambda_1$ and $\sigma=\sqrt{2/N}$, the largest standard deviation of a complex overlap entry whose real and imaginary parts are each measured with $N$ shots. The results depend strongly on these settings. Among six settings, $\rho\in\{10^{-1},10^{-3},10^{-5}\}$ with the energies either as the GEVP returns them or measured from the reference energy, the success rate on the molecules ranges from $25.5\%$ to $84.0\%$, against $88.1\%$ for STAIR. Even the best ones give an error above ten times chemical accuracy in 975 to 1{,}336 calculations, against 658 for STAIR. The best setting can only be found with the exact energies, so it cannot be chosen in practice, and we therefore use the recommended settings, which can be fixed before any measurement.

\section{Benchmark molecules}
\label{app:systems}

\begin{figure*}[!t]
\centering
\includegraphics[width=\textwidth]{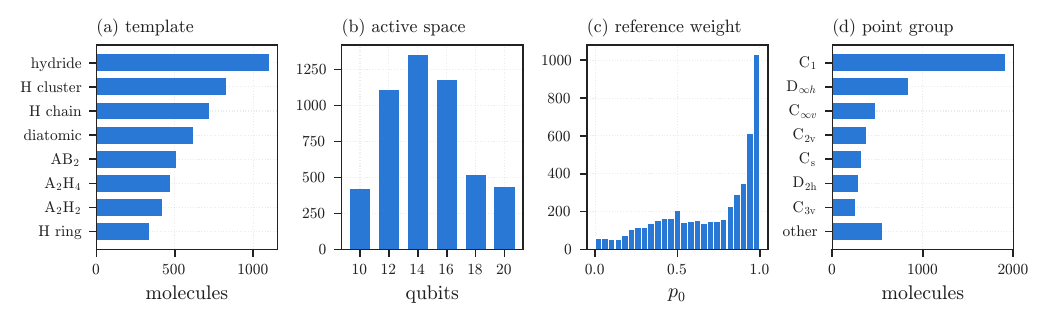}
\caption{Composition of the 5{,}000 generated benchmark molecules: (a) template, (b) number of qubits, (c) weight $p_0$ of the target state in the Hartree--Fock reference, and (d) point group.}
\label{fig:molecules}
\end{figure*}

\begin{figure*}[!t]
\centering
\includegraphics[width=\textwidth]{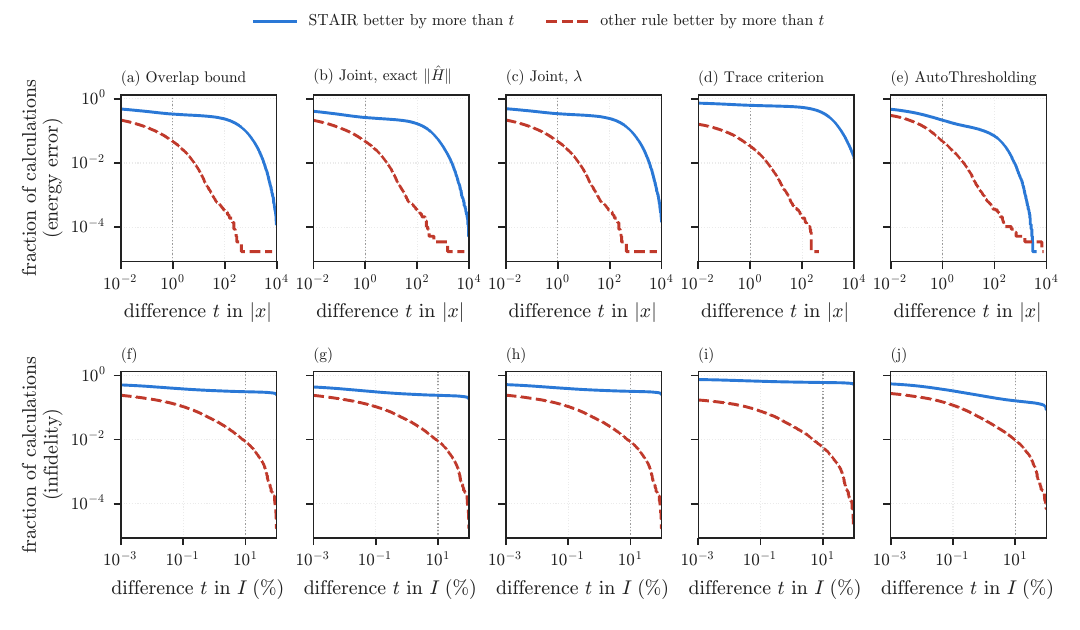}
\caption{STAIR against each other rule on the same calculations of the 4{,}893 benchmark molecules, as a function of the margin $t$. Solid: fraction of calculations in which STAIR has the smaller error by more than $t$. Dashed: fraction in which the other rule does. (a)--(e) Energy error $|x|$, in units of chemical accuracy, with a dotted line at $t=1$. (f)--(j) Infidelity $I$, in percent, with a dotted line at $t=10$.}
\label{fig:paired_curves}
\end{figure*}

\paragraph{Molecules.} Each molecule is built from one of eight templates: diatomics (as in N$_2$, C$_2$ and LiF), hydrides AH$_2$--AH$_4$ (as in H$_2$O, NH$_3$ and CH$_4$), AB$_2$ (as in CO$_2$), A$_2$H$_2$ (as in C$_2$H$_2$), A$_2$H$_4$ (as in C$_2$H$_4$), and hydrogen chains (as in linear H$_4$), rings (as in an H$_6$ ring) and clusters (as in H$_8$), with 4 to 10 hydrogen atoms. The atoms are H and the elements from Li to F and from Na to Cl in the periodic table. Each bond length is the sum of the covalent radii~\cite{Cordero2008} of its two atoms, which is close to the equilibrium length, times a stretch factor. In the hydrogen chains, rings and clusters, the bond length of H$_2$, $0.74$~\AA, takes the place of the sum of the radii. For half of the molecules the stretch factor is drawn uniformly from $[0.85,1.3]$, near equilibrium, and for the other half from $[1.3,2.6]$, where the bonds are stretched toward breaking and the Hartree--Fock reference has less weight on the target state. In addition, each molecule other than the hydrogen clusters has a $30\%$ chance of a random displacement of its atoms, with a standard deviation drawn from $0.03$--$0.25$~\AA, which lowers the point group. The charge is 0, or $\pm1$ when needed to make the number of electrons even, and the basis is STO-3G (3{,}164 molecules) or 6-31G (1{,}836)~\cite{Hehre1969,Hehre1972}. Restricted Hartree--Fock is converged with PySCF and checked for internal stability~\cite{Seeger1977}. Core and inactive orbitals are frozen, and the active space contains 4--10 canonical orbitals around the HOMO--LUMO gap, without splitting a degenerate shell. The Hamiltonian is diagonalized exactly in the determinant block of the Hartree--Fock irreducible representation ($S_z=0$). In 20 of the molecules, all stretched by a factor above 1.6, this block also contains lower singlet states whose weight in the reference is only $10^{-14}$ to $10^{-10}$; a Krylov space built from the reference cannot resolve these states, so the target is the lowest state above this weight. A molecule is kept if the reference has a weight of at least $1\%$ on the target and at least 30 eigenstates are reachable from it. The first 5{,}000 accepted molecules cover 350 formulas and 13 point groups and have 10--20 qubits (Fig.~\ref{fig:molecules}).

\paragraph{Calculations.} Every calculation uses the time step $\tau=\pi/W$, the same for every rule. Each molecule gets 32 calculations. For each, $n_c$ is drawn log-uniformly from $10^3$ to $10^6$, and $M$ is drawn from the values in $\{8,12,16,24,32,48,64\}$ at which the noiseless GEVP reaches chemical accuracy. Two of the 5{,}000 molecules reach it at none of these values and are left out. A calculation is kept if the best achievable rank reaches chemical accuracy in it, which leaves 57{,}402 of the 159{,}936 calculations, from 4{,}893 molecules. Each part of $h(k)$ is measured for $\hat H$ without its identity term, as $\lambda$ times the mean of $n_h$ shots per batch with outcomes $\pm1$, where $\lambda$ is the sum of the absolute Pauli coefficients of $\hat H$, which we compute from the molecular integrals as in Ref.~\cite{Koridon2021}. This has the variance of sampling the Pauli terms in proportion to their coefficients. $\widetilde{\mathbf H}$ is built relative to the reference energy $E_{\rm ref}$, the energy of the reference state, so each Hamiltonian entry is the measured identity-free part plus $\alpha_I-E_{\rm ref}$ times the measured overlap, where $\alpha_I$ is the identity coefficient of $\hat H$. The variance of an entry is then at most $\lambda^2/n_h+(\alpha_I-E_{\rm ref})^2/n_c$, which for a fixed total number of shots is smallest at $n_h=n_c\lambda/|\alpha_I-E_{\rm ref}|$. We use this allocation, which gives $n_h/n_c$ between $3.1$ and $38$ (median $6.6$).

Figure~\ref{fig:paired_curves} gives the paired comparison of Fig.~\ref{fig:paired} at every margin $t$, for both the energy and the infidelity.

\section{Common molecules}
\label{app:real}

\begin{figure*}[!t]
\centering
\includegraphics[width=\textwidth]{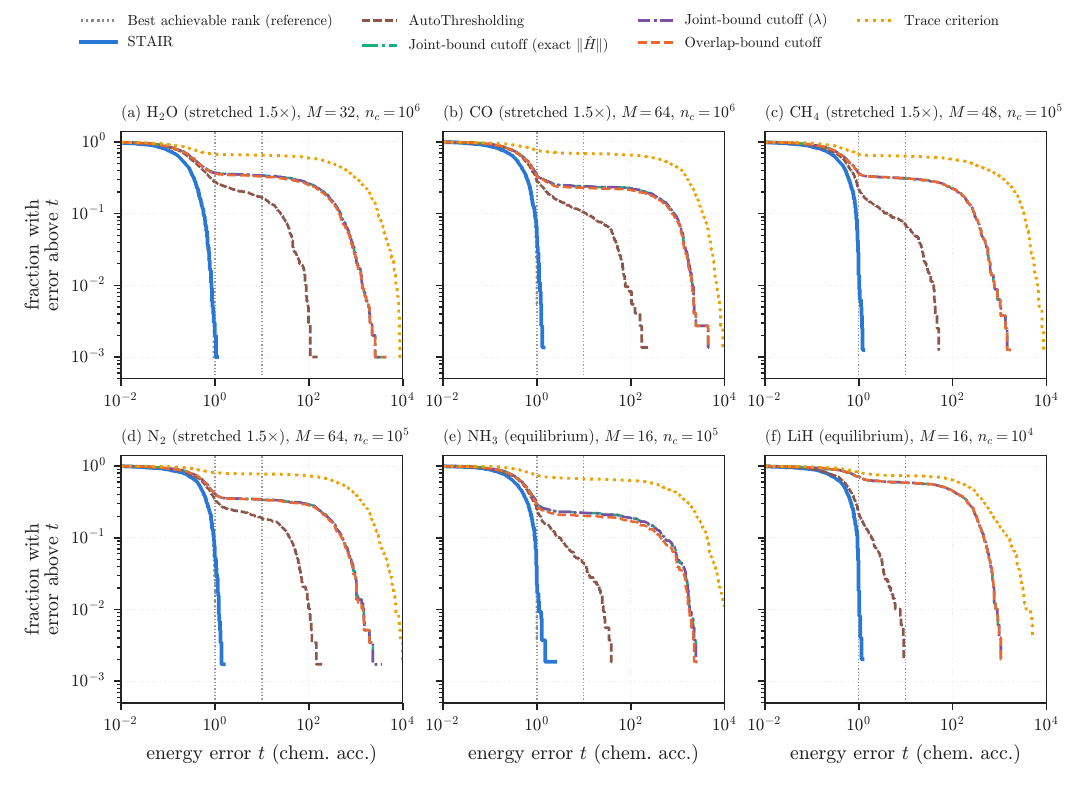}
\caption{Energy error distributions of each rule on the six common molecules of Fig.~\ref{fig:illustrative}: fraction of the calculations of each molecule with an energy error above $t$, in units of chemical accuracy, with dotted lines at $t=1$ and 10.}
\label{fig:real_curves}
\end{figure*}

Figure~\ref{fig:real_curves} gives, for each molecule of Fig.~\ref{fig:illustrative}, the fraction of calculations with an energy error above $t$. The curves of STAIR fall to zero near chemical accuracy on every molecule, while those of the other rules reach hundreds to thousands of times chemical accuracy.

\section{Hardware data}
\label{app:hardware}

\begin{figure*}[!t]
\centering
\includegraphics[width=\textwidth]{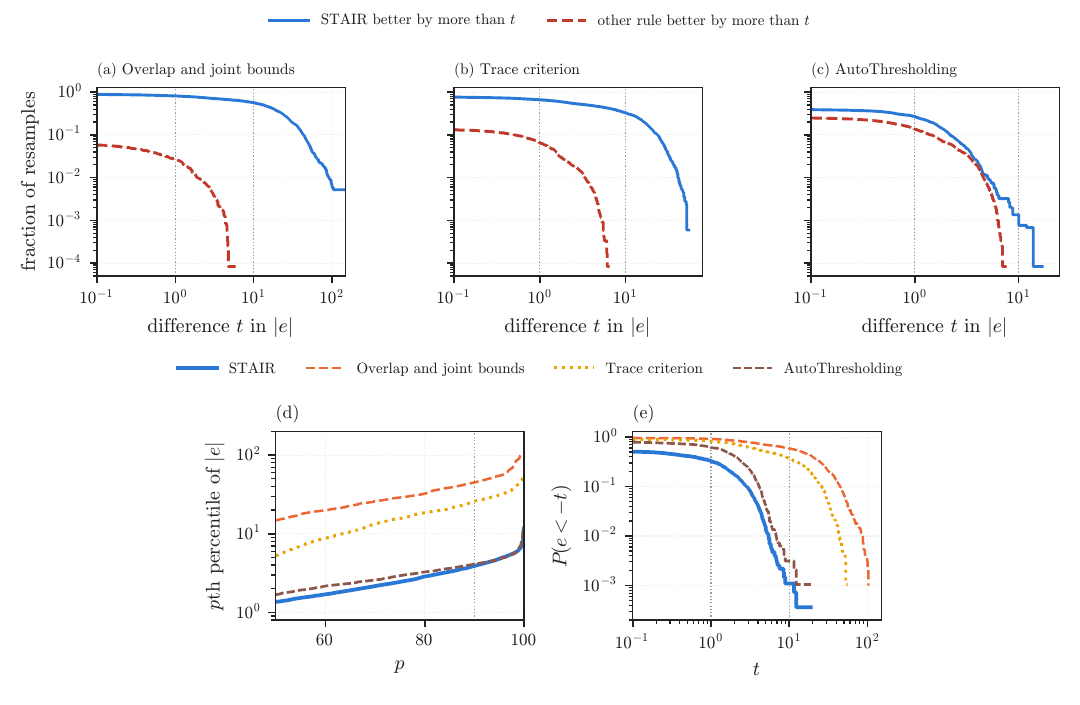}
\caption{Paired comparisons and error percentiles on the 57-qubit hardware data, over 960 bootstrap resamples, with STAIR run on 100 random divisions of the twirls into 25 batches. (a)--(c) Fraction of resamples in which STAIR (solid) or the other rule (dashed) has the smaller $|e|$ by more than $t$. (d) $p$th percentile of $|e|$. (e) Fraction of resamples with $e<-t$.}
\label{fig:hw_partitions}
\end{figure*}

\begin{figure}[!t]
\centering
\includegraphics[width=\columnwidth]{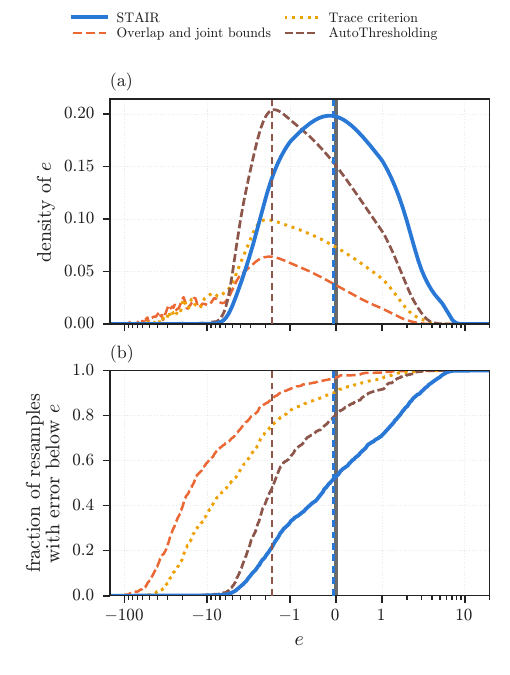}
\caption{Signed errors on the 57-qubit hardware data, for the rules of Fig.~\ref{fig:hw_partitions}. (a) Smoothed density of $e$. (b) Fraction of resamples with error below $e$. Dashed lines mark the mean errors of STAIR and AutoThresholding.}
\label{fig:hw_signed_full}
\end{figure}

The experiment of Sec.~\ref{sec:hardware} used 57 qubits of the processor, 56 for the sites and one as the control qubit of a Hadamard-test variant in which only the state preparation is controlled~\cite{Yoshioka2025}. The Krylov basis has $M=10$ vectors with $\tau=0.5$, prepared with Trotter circuits. Each lag was measured in four circuit settings, each with 300 random Pauli twirls~\cite{vandenBerg2023} of 500 shots, so each real and imaginary part of $c(k)$ has $N=150{,}000$ shots, at the native gate noise and with the noise amplified by factors of $1.5$ and 3~\cite{Kim2023}. The authors corrected the readout errors~\cite{vandenBerg2022} and extrapolated each measured value to zero gate noise~\cite{Temme2017,Kim2023} from these three levels. Here $c(k)$ and $h(k)$ come from the same circuits, so $\Delta\mathbf S$ and $\Delta\mathbf H$ are correlated, unlike in our simulations.

The authors publish the final measured matrices, built from all 300 twirls, together with the raw counts. Every rule receives these matrices. STAIR also needs the data in batches, so we divide the 300 twirls into $B=25$ batches of 12. Each leave-one-out sample is processed exactly as the authors processed the full data, with the same readout correction and extrapolation to zero noise, applied to the twirls of the other 24 batches. The extrapolation fits a curve to the measured values, so it cannot be applied batch by batch and averaged, and it is repeated for each leave-one-out sample. Applied to all 300 twirls, this processing reproduces the published matrices to $10^{-7}$. STAIR uses the leave-one-out matrices only for its error bars, so we pass it these 25 refitted pairs directly. In Sec.~\ref{sec:hw_rules}, the batches are first 25 consecutive groups of 12 twirls in their measured order. For the random divisions, the 300 twirls are assigned to the 25 batches at random, 12 to each, for 100 independent assignments, and the leave-one-out matrices are refitted for each.

The authors estimated their error bars from 960 bootstrap resamples. Each is built by resampling the 300 twirls at random and repeating the whole processing. We use them as they are published. They have no batches, so STAIR cannot be run on them, and every rule keeps the rank that it returns on the measured matrices. A bootstrap resample with fewer than $r$ positive overlap eigenvalues has no energy at rank $r$. This happens in 5, 201, 561 and 880 of the 960 resamples at ranks 7, 8, 9 and 10, and at no lower rank. We count such a resample as a failure of the rule, with an infinite $|e|$, and leave it out of the mean error, the largest error and Fig.~\ref{fig:hw_signed_full}.

Figure~\ref{fig:hw_partitions} gives the full distributions behind Fig.~\ref{fig:hw_rules}: the paired differences at every margin $t$, the $p$th percentile of $|e|$ and the fraction of resamples with $e<-t$. Figure~\ref{fig:hw_signed_full} gives the distribution of the signed errors behind Fig.~\ref{fig:hw_signed}.

\section{STAIR on spin and lattice models}
\label{app:spin}

\begin{figure*}[!t]
\centering
\includegraphics[width=\textwidth]{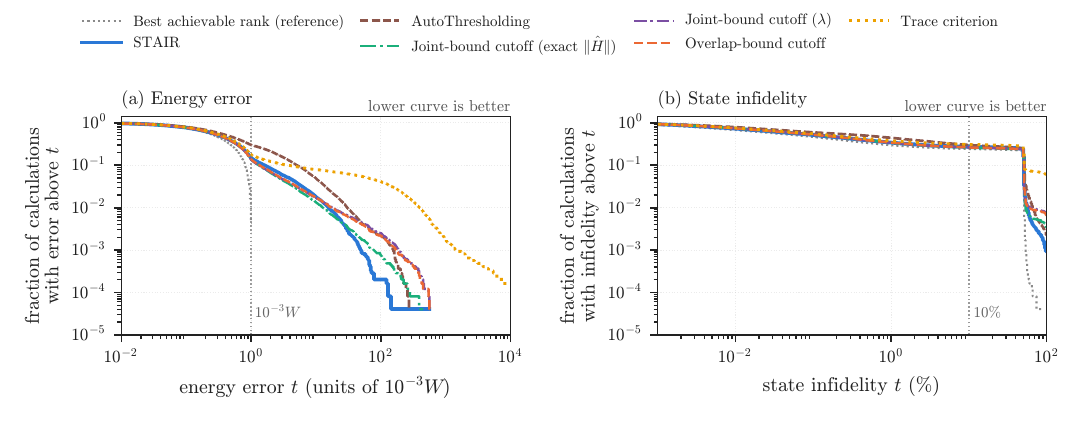}
\caption{Error distributions of each rule on 24{,}639 calculations of the benchmark spin and lattice models, with errors in units of $10^{-3}W$. The panels are as in Fig.~\ref{fig:benchmark}.}
\label{fig:spin}
\end{figure*}

\begin{table*}[!t]
\caption{Error statistics of each rule on 24{,}639 calculations of the benchmark spin and lattice models, with $x=e/(10^{-3}W)$. The columns are as in Table~\ref{tab:main}.}
\begin{ruledtabular}
\begin{tabular}{lcccccccccc}
 & \multicolumn{6}{c}{Energy} & \multicolumn{4}{c}{Infidelity} \\
\cline{2-7}\cline{8-11}
Rule & Median $|x|$ & Success & $|x|>100$ & $x<-1$ & p90 & ES90 & Median & $I\le10\%$ & $I>90\%$ & p90 \\
\hline
STAIR & 0.325 & 85.1 & 5 & 196 & 1.60 & 7.32 & 0.121 & 72.7 & 39 & 50.2 \\
Overlap-bound cutoff~\cite{Lee2024} & 0.320 & 86.3 & 53 & 598 & 1.34 & 11.2 & 0.133 & 73.6 & 193 & 50.2 \\
Joint-bound cutoff (exact $\lVert\hat H\rVert$)~\cite{Kanasugi2025} & 0.319 & 86.5 & 18 & 497 & 1.30 & 7.08 & 0.131 & 74.0 & 112 & 50.2 \\
Joint-bound cutoff ($\lambda$) & 0.320 & 86.6 & 61 & 624 & 1.31 & 11.8 & 0.132 & 73.6 & 205 & 50.2 \\
Trace criterion~\cite{Getelina2024} & 0.358 & 82.3 & 1{,}009 & 2{,}605 & 3.74 & 221 & 0.181 & 69.0 & 1{,}613 & 50.7 \\
AutoThresholding~\cite{Epperly2022} & 0.433 & 70.1 & 52 & 465 & 5.05 & 17.0 & 0.477 & 70.0 & 80 & 50.4 \\
Best achievable rank & 0.270 & 100 & 0 & 0 & 0.800 & 0.895 & 0.065 & 75.7 & 0 & 50.1 \\
\end{tabular}
\end{ruledtabular}
\label{tab:spin}
\end{table*}

\begin{table}[!htb]
\caption{Success rate and percentage of calculations with $|x|>10$, in percent, for STAIR and the overlap-bound cutoff, by the noise scale $Q$, the noise of a Hamiltonian entry relative to that of an overlap entry, scaled to the target accuracy (defined in the text).}
\begin{ruledtabular}
\begin{tabular}{llrcc}
Set & $Q$ & Calculations & STAIR & \begin{tabular}[b]{@{}c@{}}Overlap\\bound\end{tabular} \\
\hline
Molecules & 0.5--1 & 325 & 92.9 / 0.3 & 84.6 / 9.5 \\
 & 1--2 & 5{,}747 & 89.5 / 0.7 & 78.6 / 13.4 \\
 & 2--4 & 20{,}868 & 88.2 / 1.0 & 72.4 / 19.0 \\
 & 4--8 & 20{,}731 & 88.2 / 1.2 & 60.3 / 31.4 \\
 & $>8$ & 9{,}731 & 86.6 / 1.7 & 30.8 / 62.3 \\
Spin and lattice & $<0.5$ & 2{,}279 & 75.3 / 7.1 & 75.0 / 3.6 \\
 & 0.5--1 & 21{,}412 & 85.9 / 1.2 & 87.6 / 1.2 \\
 & 1--2 & 948 & 89.6 / 1.3 & 84.4 / 8.9 \\
\end{tabular}
\end{ruledtabular}
\label{tab:Q}
\end{table}

This appendix gives the results on 1{,}981 benchmark spin and lattice models. STAIR performs well on both these models and the molecules, whereas the cutoff rules lose accuracy on the molecules and AutoThresholding on the spin models.

\paragraph{Systems.} Six families are drawn in equal numbers: the XXZ model with anisotropy $\Delta\in[0.2,2]$, the $J_1$--$J_2$ Heisenberg model with $J_2\in[0,1]$, a disordered Heisenberg model with couplings in $[0.5,1.5]$, anisotropy in $[0.5,1.5]$ and random longitudinal fields of strength up to $h\in[0,2]$, the transverse-field Ising model with field $h\in[0.3,3]$, the mixed-field Ising model with transverse field in $[0.3,1.5]$ and longitudinal field in $[0.05,1]$, and the Fermi--Hubbard model at half filling with $U/t\in[1,8]$, mapped with the Jordan--Wigner transformation. The models are placed on open chains, rings, two-leg ladders and small two-dimensional patches with 8--14 qubits (8--10 for the Ising models). The references are product states that are easy to prepare: N\'eel, domain-wall and random basis states, $\ket{+}^{\otimes n}$, $\ket{0}^{\otimes n}$, and products of nearest-neighbour singlets. Each Hamiltonian is diagonalized exactly in the conserved sector of its reference, and a system is kept if the reference has a weight of at least $1\%$ on the ground state and reaches at least 30 levels. Of 2{,}000 drawn systems, 1{,}981 are kept. Their calculations are generated as for the molecules (Appendix~\ref{app:systems}), with the accuracy $10^{-3}W$ in place of chemical accuracy, and every model reaches this accuracy at one or more of the values of $M$.

\paragraph{Results.} Table~\ref{tab:spin} and Fig.~\ref{fig:spin} compare the rules on the 24{,}639 kept calculations, with errors in units of $10^{-3}W$. The panels and columns are read as in Fig.~\ref{fig:benchmark} and Table~\ref{tab:main}. On these models, STAIR performs about as well as the overlap-bound and joint-bound cutoffs. It reaches the accuracy in $85.1\%$ of the calculations, against $86.3\%$ and $86.5\%$, and it has the fewest large errors, with 5 calculations above one hundred times the accuracy, against 53 and 18. The few points that it gives up come from early stops, which cost little, because the median error of these misses is $2.3$ times the accuracy. AutoThresholding reaches the accuracy in only $70.1\%$ of the calculations. Many Ising models have a ground state with a partner close in energy, so every rule, including the best achievable rank, returns a state with a large infidelity in many calculations, and the infidelities separate the rules only in the far tail.

\paragraph{Why the other cutoffs fail on the molecules and STAIR wins.} The difference between the two sets follows the size of the Hamiltonian noise. Each Hamiltonian shot has the outcomes $\pm\lambda$, where $\lambda$ is the sum of the absolute Pauli coefficients of $\hat H$ (Appendix~\ref{app:systems}), so the noise of a measured Hamiltonian entry, compared with that of an overlap entry and in units of the width of the spectrum, is at most $(\lambda/W)\sqrt{n_c/n_h}$. We write $Q$ for this ratio times $10^{-3}W/e_{\rm target}$, which is 1 for the spin models and accounts for the smaller relative accuracy required for the molecules. Its median is $4.2$ for the molecules and $0.61$ for the spin models. A cutoff set by the overlap noise ignores the Hamiltonian noise (Sec.~\ref{sec:cutoff_misses}), so it should fail more often as $Q$ grows. Table~\ref{tab:Q} shows that it does. On the molecules, the success rate of the overlap-bound cutoff falls from $85\%$ at $Q\le1$ to $31\%$ at $Q>8$. STAIR tests the Hamiltonian noise along each direction, and its success rate stays between $87\%$ and $93\%$ at every $Q$. Most spin calculations have $Q\le1$, where the Hamiltonian noise is small and the cutoffs work. In the spin calculations with $1<Q\le2$, STAIR again does better than the overlap-bound cutoff, as on the molecules. STAIR is therefore the rule that stays accurate across both sets and every noise scale.

\section{STAIR on unitary QKSD}
\label{app:uqksd}

In a unitary version of QKSD, which we call UQKSD, the GEVP uses the propagator $e^{-i\hat H\tau}$ in place of $\hat H$~\cite{Klymko2022,Cortes2022}. Its matrix is $F_{jk}=\bra{\phi_j}e^{-i\hat H\tau}\ket{\phi_k}=c(k-j+1)$, and the overlap matrix is the same $S_{jk}=c(k-j)$ as in QKSD. Both matrices are therefore built from the same measured lags $c(k)$, and $\hat H$ is never measured. There is no Hamiltonian noise separate from the overlap noise, so the failure of an overlap cutoff described in Sec.~\ref{sec:cutoff_misses} does not arise. Each eigenvalue $\mu$ of $\mathbf F\mathbf c=\mu\widetilde{\mathbf S}\mathbf c$ approximates $e^{-iE\tau}$ for an energy $E$ of $\hat H$, measured from the reference energy, so the energy follows from its phase, $E=E_{\rm ref}-\arg\mu/\tau$. At $\tau=\pi/W$, every populated level has a phase within $\pi$ of the reference energy, so this phase gives the energy without ambiguity, and we report the lowest such energy. The matrix $\mathbf F$ is not Hermitian, so $\mu$ is complex, and noise can give roots that do not belong to any energy of $\hat H$. We select the roots as in Ref.~\citenum{Jain2026}. We keep the roots with $\big||\mu|-1\big|<0.1$, fit the measured lags $c(0),\dots,c(M-1)$ by $c(k)=\sum_ia_i\mu_i^k$ over these roots, and keep those with $|a_i|$ larger than $10^{-2}$ times the largest $|a_i|$. We report the lowest energy among the kept roots.

We run the overlap-bound cutoff and STAIR on this GEVP with the same choice of root. Because $\mu$ is complex, STAIR marks a direction when the real and imaginary parts of its contrast, with $\mu$ in place of the energy, are resolved together from their batch noise, and it accepts a move when the change of the energy, of either sign, is resolved or the move is quiet. It starts from the lowest rank at which a root is kept.

We ran UQKSD on 3{,}570 calculations of the benchmark molecules, with $\tau=\pi/W$ and the same total number of measurements as in QKSD, taking the $M$ and $n_c$ of benchmark calculations in which the best achievable rank of QKSD reaches chemical accuracy (Sec.~\ref{sec:methods}). STAIR and the overlap-bound cutoff reach chemical accuracy in $95.1\%$ and $94.7\%$ of them, close to the $96.8\%$ of the best achievable rank, and both exceed ten times chemical accuracy in only 4 calculations. In UQKSD, the two rules perform equally well, because without separate Hamiltonian noise the overlap-bound cutoff already removes the noisy directions. STAIR thus loses nothing where an overlap cutoff is enough and removes the large errors where it is not, so it can be used in either form of QKSD without knowing in advance which noise dominates.

\section{Other ways to control noise in the GEVP}
\label{app:other}

The methods in this appendix control the noise by changing the matrices or the way the root is chosen. They do not propose a way to choose the cutoff or the retained rank, so they are not thresholding rules.

\paragraph{Eigenvector heuristics.} Epperly, Lin, and Nakatsukasa also select the root from a nearly untruncated GEVP by heuristics based on the norm of the Ritz vector and its overlap with the reference, and report that these fail for some noise draws~\cite{Epperly2022}. We ran six variants on the 57{,}402 calculations of the benchmark molecules. Each scores the roots by either the Ritz-vector norm or the overlap with the reference, and then takes the root with the largest score, the lowest of the five roots with the largest scores, or the lowest root whose score exceeds $10^{-2}\lVert\widetilde{\mathbf S}\rVert$. They reach chemical accuracy in $58.0$--$69.6\%$ of the calculations and exceed ten times chemical accuracy in 3{,}074 to 13{,}836, against $88.1\%$ and 658 for STAIR.

\paragraph{Diagonal loading.} Zhang and co-workers add multiples of the identity to both matrices, a form of diagonal loading~\cite{Carlson1988}, with radii taken from high-probability bounds on $\lVert\Delta\mathbf H\rVert$ and $\lVert\Delta\mathbf S\rVert$, and return the lowest eigenvalue of the loaded GEVP as the energy~\cite{Zhang2024}. When these bounds hold, and with the energies shifted to be negative, this eigenvalue cannot lie below $E_0$, and in the 57{,}402 calculations of the benchmark molecules (Sec.~\ref{sec:results}) it never does. It lies above $E_0$ by an amount that grows with the radii, however, and it reaches chemical accuracy in only $3.1\%$ of these calculations, against $88.1\%$ for STAIR. As an additional check that is not part of their method, we also computed the energy of the state $\mathbf c$ returned by the loaded GEVP with the measured matrices, $\mathbf c^\dagger\widetilde{\mathbf H}\mathbf c/\mathbf c^\dagger\widetilde{\mathbf S}\mathbf c$. For the thresholding rules, this is the eigenvalue of the truncated GEVP that they return, but for diagonal loading it differs from the loaded eigenvalue. This energy reaches chemical accuracy in $79.4\%$ of the calculations, against $88.1\%$ for STAIR, but it has no guarantee against falling below $E_0$, and it lies below $E_0$ by more than chemical accuracy in 3{,}008 calculations, against 585 for STAIR.

\paragraph{Loading the overlap matrix only.} Loading only $\widetilde{\mathbf S}$, with the radius of diagonal loading, leaves the Hamiltonian noise in the weak directions. On the benchmark molecules, its lowest root lies more than chemical accuracy below $E_0$ in $99.7\%$ of the calculations, and its state reaches chemical accuracy in $0.2\%$.

\paragraph{Rotation before thresholding.} De Vriendt and co-workers threshold a rotated combination of $\widetilde{\mathbf S}$ and $\widetilde{\mathbf H}$~\cite{DeVriendt2026}. The rotation changes the matrices that are thresholded, but the paper does not give a way to choose the cutoff: it compares rotated and ordinary thresholding at the same cutoffs on a fixed grid. Without such a rule there is no retained rank to compare with the other rules, so we did not run it.

\paragraph{Fix--Heiberger reduction.} Epperly, Lin, and Nakatsukasa note that the authors of this method~\cite{FixHeiberger1972} advise against it for nearly singular pairs~\cite{Epperly2022}.

\bibliographystyle{apsrev4-2}
\bibliography{references}

\end{document}